\documentclass[11pt, twoside]{article}

\usepackage[centertags]{amsmath}
\usepackage[section]{placeins}
\usepackage{amsfonts}
\usepackage{amssymb, amsthm, fancybox, array, natbib, mathrsfs, hyperref}
\usepackage{graphicx}
\usepackage[misc]{ifsym}
\usepackage{amscd}
\usepackage{psfrag}
\usepackage{enumerate}
\usepackage[utf8]{inputenc}
\usepackage[T1]{fontenc}
\usepackage{caption}
\usepackage{subcaption}
\usepackage{pxfonts}
\usepackage{dsfont}
\usepackage{float}
\usepackage{newlfont}
\usepackage{multirow}
\usepackage{booktabs}
\usepackage{bm}
\usepackage{adjustbox}
\usepackage{algorithm}
\usepackage{algpseudocode}
\usepackage[top=50mm, bottom=20mm, left=30mm, right=40mm]{geometry}
\usepackage{xcolor}
\usepackage{pgfplots}
\usepackage{diagbox}
\usepackage{hyphenat}
\pgfplotsset{compat=1.18}

\hypersetup{
  colorlinks=true,
  linkcolor=red,
  citecolor=blue,
  urlcolor=blue
}

\graphicspath{{images/}{./}}

\newtheorem{theorem}{Theorem}[section]
\newtheorem{lemma}[theorem]{Lemma}
\newtheorem{proposition}[theorem]{Proposition}
\newtheorem{corollary}[theorem]{Corollary}
\theoremstyle{definition}

\theoremstyle{remark}

\numberwithin{equation}{section}

\newcommand{\diag}{\textrm{diag}}
\newcommand{\tr}{\textrm{tr}}
\newcommand{\mathbfcal}[1]{\boldsymbol{\mathcal{#1}}}
\newcommand{\uh}[1]{{#1}_h}

\begin{document}

\setcounter{page}{1}
\thispagestyle{empty}
\vskip-0.5cm

\markboth{~~\hrulefill~~ \small Adikorley et al.}
{\small  Data-Adaptive and Regularized SSA Extensions ~~\hrulefill~~ }

\topmargin=0mm
\vspace{2cm}

\noindent{\Large\textbf{A Hilbertian Framework for Singular Spectrum Analysis: Data-Adaptive and Regularized Extensions}}\\[0.7cm]
\noindent\textbf{ 
Ishmael Jesse Adikorley$^{1}$, Hossein Haghbin$^{2}$, and Mehdi Maadooliat$^{1}$}\\\\
{\small  
$^{1}$Dept. of Mathematical and Statistical Sciences, Marquette University, Milwaukee, WI, USA.\\
$^{2}$Department of Statistics, Persian Gulf University, Bushehr, Iran.}\\\\
\renewcommand{\thefootnote}{}
\footnotetext{\hskip-0.6cm 
Ishmael Jesse Adikorley (jesse.adikorley@marquette.edu).\\
Hossein Haghbin (haghbin@pgu.ac.ir).\\
Mehdi Maadooliat (mehdi.maadooliat@marquette.edu) \textsc{\textbf{Corresponding Author}}.}
\vspace{0.7cm}

{\noindent\textbf{Abstract.}}
We introduce \emph{Hilbertian Singular Spectrum Analysis} ($\mathcal{H}$SSA), a generalization of classical Singular Spectrum Analysis (SSA) for time series whose observations lie in a Hilbert space. The proposed framework naturally accommodates functional time series ($\mathcal{F}$TS), an important class of high-dimensional time series in which each observation is a function, by representing the data through trajectory operators in suitable product Hilbert spaces. Using an operator-based singular value decomposition, $\mathcal{H}$SSA provides a unified formulation for extracting and reconstructing dominant temporal structures without requiring restrictive stationarity assumptions. To improve stability and reduce sensitivity to short-scale noise, we develop a regularized version, r$\mathcal{H}$SSA, which incorporates smoothness directly into the decomposition. We also introduce a data-adaptive approach, $\mathcal{D}$SSA, in which empirical basis elements are constructed from the observed data, substantially improving computational efficiency and scalability for large-scale or finely discretized $\mathcal{H}$TS. Combining this data-adaptive representation with regularized SVD yields r$\mathcal{D}$SSA, which preserves the computational advantages of $\mathcal{D}$SSA while producing smoother and more interpretable components. Recurrent and vector forecasting algorithms are further developed within the proposed Hilbert-space framework. Simulation studies and an empirical analysis of Callcenter data show that the proposed methods provide accurate reconstruction, competitive forecasting performance within the SSA family, and substantial computational gains. The results demonstrate that regularization improves smoothness, stability, and interpretability, while the data-adaptive formulations offer a scalable alternative for modern high-dimensional time series applications.\\[.5mm]


\renewcommand{\thefootnote}{\arabic{footnote}}
\setcounter{footnote}{0}

\vspace*{0.3cm}

\section{Introduction}
Singular Spectrum Analysis (SSA) is a flexible nonparametric method for exploratory time series analysis. Unlike model-based or confirmatory approaches, SSA does not require restrictive assumptions such as stationarity, linearity, or normality. It has been widely used for detecting, extracting, and forecasting trend and periodic components in time series \citep{golyandina2001, mohammad2011comparing, mahmoudvand2016missing}. The method begins by embedding the observed series into a trajectory matrix through a sliding window of fixed length. This matrix is then decomposed into eigentriples, consisting of singular values and their associated left and right singular vectors, which provide the building blocks for component reconstruction \citep{alexandrov2008method}.

Several extensions of SSA have been developed to accommodate more complex data structures. Multivariate SSA (MSSA) generalizes SSA to systems of related time series and has been studied in a variety of settings \citep{golyandina2013, mahmoudvand2013mssa, hassani2018}. Other extensions include SSA for two-dimensional data \citep{Golyandina2015} and, more recently, Functional Singular Spectrum Analysis ($\mathcal{F}$SSA), which adapts SSA to functional time series through the framework of Functional Data Analysis (FDA) \citep{ramsay2005, ramsay2007, haghbin2021}. By treating each observation as a function, $\mathcal{F}$SSA is able to identify dominant modes of variation in $\mathcal{F}$TS data and has been shown to perform favorably relative to dynamic Functional Principal Component Analysis and MSSA in extracting underlying components \citep{trinka2023}.

We introduce Hilbertian SSA ($\mathcal{H}$SSA) as a general framework for analyzing time series whose observations take values in a Hilbert space. Building on the operator-based formulation of $\mathcal{F}$SSA, this framework provides a unified representation of classical SSA, MSSA, and $\mathcal{F}$SSA. Its purpose is to bring these methods into a common setting and provide a foundation for developing data-adaptive representations, rather than to introduce a new operator singular value decomposition. The embedding, decomposition, grouping, and reconstruction steps retain the principles established in the SSA and $\mathcal{F}$SSA literature.

Within this framework, we introduce data-adaptive SSA ($\mathcal{D}$SSA), the principal methodological contribution of this work. This approach constructs a reduced set of basis elements empirically from the observed data rather than using a pre-specified basis in the implementation. The resulting representation is intended to capture the dominant structure of the observations while reducing the computational burden of the trajectory decomposition. This is particularly useful for high-dimensional or densely observed functional time series, where a fixed-basis representation may require many basis elements to capture important features adequately.

Regularization plays an important role in stabilizing estimation and reducing overfitting, particularly in complex or high-dimensional settings. In Functional Principal Component Analysis (FPCA), regularization is commonly used to improve the smoothness, stability, and interpretability of functional principal components. Early work by \cite{Silverman1996} introduced regularization as a way to refine functional principal component estimation. Subsequent studies extended these ideas to sparse functional data and sparse longitudinal data, emphasizing the role of regularization in handling sparsity and irregular observation times \citep{Gareth2000, Yao2005}. Related smoothing and regularization strategies, including the selection of basis functions and tuning parameters, are also central to the broader Functional Data Analysis framework \citep{ramsay2005}. More recently, \cite{huang2008} proposed a regularized FPCA approach that applies penalized SVD to the data matrix, with the goal of reducing estimator variability and limiting the influence of noise in functional data.

In $\mathcal{F}$TS analysis, regularization can reduce model complexity and prevent overfitting by encouraging the estimated components to capture the underlying signal rather than high-frequency noise or irrelevant variation. A similar issue arises in $\mathcal{H}$SSA, where the absence of regularization may lead to unstable or overly complex components, particularly when observations are represented using many basis functions or when the sample size is limited. Motivated by penalized SVD \citep{huang2008} and related regularization methods in FDA \citep{Silverman1996, Yao2005, ramsay2005, maadooliat2015integrating}, we extend penalized SVD to operators in Hilbert spaces and refer to the resulting decomposition as regularized $\mathcal{H}$SVD, denoted by r$\mathcal{H}$SVD. Replacing the standard $\mathcal{H}$SVD step in $\mathcal{H}$SSA with r$\mathcal{H}$SVD yields regularized $\mathcal{H}$SSA, denoted by r$\mathcal{H}$SSA, which is applied to multivariate time series and univariate $\mathcal{F}$TS as particular forms of $\mathcal{H}$TS. Additionally, we introduce regularized $\mathcal{D}$SSA, denoted by r$\mathcal{D}$SSA. In $\mathcal{D}$SSA, the \emph{data-adaptive} basis elements used to represent and reconstruct the $\mathcal{H}$TS are not inherently smooth. To address this limitation, r$\mathcal{D}$SSA regularizes the empirical basis construction, thereby promoting smoothness in both the basis elements and the extracted components while preserving the computational advantages and robustness of $\mathcal{D}$SSA.

Forecasting stochastic processes is a central objective in time series analysis. In classical SSA, two widely used nonparametric forecasting procedures are recurrent forecasting and vector forecasting \citep{golyandina2001}. For functional time series, forecasting methods have been developed for applications such as mortality-rate prediction, with extensions designed to improve robustness and predictive accuracy in practical settings \citep{Hyndman2007, Hyndman2009, Beyaztas2019, Shang2019}. However, these approaches typically perform dimension reduction without explicitly incorporating the temporal dependence structure, which may lead to the loss of information relevant for prediction \citep{Hyndman2007}. To address this issue, forecasting methods based on $\mathcal{F}$SSA were developed to preserve temporal dependence during component extraction, without imposing stationarity assumptions \citep{trinka2023}. Building on these ideas, we introduce recurrent and vector forecasting procedures within the proposed $\mathcal{H}$SSA framework.

The remainder of the paper is organized as follows. Section~2 introduces the $\mathcal{H}$SSA framework, including its mathematical foundation, algorithmic structure, and connections to classical SSA, MSSA, and $\mathcal{F}$SSA. Section~3 presents the regularization framework, including r$\mathcal{H}$SVD and its use in constructing regularized $\mathcal{H}$SSA methods for different forms of $\mathcal{H}$TS. Section~4 describes the finite-dimensional implementation of the proposed methods and introduces $\mathcal{D}$SSA and r$\mathcal{D}$SSA. Section~5 develops recurrent and vector forecasting procedures within the $\mathcal{H}$SSA framework. Section~6 presents simulation studies and an empirical analysis of the Callcenter data. Section~7 concludes the paper and discusses directions for future work.

\section{Singular Spectrum Analysis for Time Series in Hilbert Space ($\mathcal{H}$SSA)}
In this section, we introduce $\mathcal{H}$SSA as a framework for analyzing time series whose observations lie in a Hilbert space. The proposed formulation extends the basic principles of SSA to $\mathcal{H}$TS data by replacing the trajectory matrix of classical SSA with a trajectory operator. The central step in $\mathcal{H}$SSA is the singular value decomposition of this trajectory operator, which yields rank-one operators that represent dominant patterns of variation in the observed time series. As in classical SSA, these rank-one components are determined by eigentriples consisting of singular values and the corresponding left and right singular vectors or functions, depending on the underlying space \citep{golyandina2001, mahmoudvand2013mssa, haghbin2021}. We first present the mathematical foundation of $\mathcal{H}$SSA, then describe the algorithm and discuss how classical SSA, MSSA, and $\mathcal{F}$SSA arise as special cases of the proposed framework.

\subsection{Mathematical Foundation of $\mathcal{H}$SSA}

We begin this section by outlining the mathematical foundations that underlie the development of $\mathcal{H}$SSA. For $\vartheta \in \mathbb{H}_1 \;\text{and}\; \xi \in \mathbb{H}_2$, where $\mathbb{H}_1 \;\text{and}\; \mathbb{H}_2$ are Hilbert spaces, we define the tensor (outer) product operator $ \vartheta \otimes \xi: \mathbb{H}_1 \rightarrow \mathbb{H}_2$ by $(\vartheta \otimes \xi)h:= \langle \vartheta,h \rangle_{\mathbb{H}_1} \xi$, where $h \in \mathbb{H}_1$. 

\subsubsection{Singular Value Decomposition in Hilbert Space ($\mathcal{H}$SVD)}
Let $\mathbb{H}_1$ and $\mathbb{H}_2$ be Hilbert spaces with inner products $\langle \cdot , \cdot \rangle_{\mathbb{H}_k}$ and norms $\Vert \cdot \Vert_{\mathbb{H}_k}, \; k=1,2$. The following theorem presents the SVD for an operator in a Hilbert space.
\begin{theorem}\label{thm_HSVD}
	Suppose $\pmb{\Gamma}:\mathbb{H}_1 \rightarrow \mathbb{H}_2$ is a compact operator. There exist orthonormal systems $\{\vartheta_k\}\subset\mathbb{H}_1$ and $\{\xi_k\}\subset\mathbb{H}_2$ such that
	\begin{equation}\label{SVD_trj}
		\pmb{\Gamma}=\sum_{k=1}^{\infty} \sqrt{\lambda_k}  (\vartheta_k\otimes \xi_k),
	\end{equation}
	where $\{\lambda_k\}$ is a nonincreasing sequence of positive scalars, and the equation \eqref{SVD_trj} is interpreted as:
    \begin{equation*}\label{SVD_trj_imp}
		\pmb{\Gamma}\mathfrak{a}=\sum_{k=1}^{\infty} \sqrt{\lambda_k}  \langle \mathfrak{a} , \vartheta_k \rangle_{\mathbb{H}_1} \xi_k,
	\end{equation*}
    for any $\mathfrak{a} \in \mathbb{H}_1$.
\end{theorem}   

Theorem~\ref{thm_HSVD} follows from the operator singular value decomposition in Theorem~4.3.1 of \cite{Hsing2015}. The quantities $\{\sqrt{\lambda_k}\}$ are the singular values of $\pmb{\Gamma}$, while $\{\xi_k\}$ and $\{\vartheta_k\}$ are the left and right singular elements, respectively. The collection $\left(\sqrt{\lambda_k}, \xi_k, \vartheta_k\right)$ represents the $k$th eigentriple of $\pmb{\Gamma}$, with $\pmb{\Gamma}_k = \sqrt{\lambda_k}\vartheta_k \otimes \xi_k$. In the finite-rank case, with rank $r$, the operator can be written as $\pmb{\Gamma}=\sum_{k=1}^{r}\pmb{\Gamma}_k$.

The adjoint $\pmb{\Gamma}^*$ exists and is given by
	\begin{equation*}\label{SVD_adjt}
		\pmb{\Gamma}^*\mathfrak{b}=\sum_{k=1}^{\infty} \sqrt{\lambda_k} \langle \xi_k, \mathfrak{b} \rangle_{\mathbb{H}_2} \vartheta_k, \quad \text{for any}\; \mathfrak{b} \in \mathbb{H}_2.
	\end{equation*}
For a given Hilbert space $\mathbb{H}$, let $\mathbb{H}^L$ denote the Hilbert space formed by the Cartesian product of $L$ copies of $\mathbb{H}$, equipped with the inner product  
$$\langle \pmb{x}, \pmb{y} \rangle_{\mathbb{H}^L} = \sum_{i=1}^{L} \langle x_i, y_i \rangle_{\mathbb{H}}.$$
We define $\mathbb{H}^{L \times K}$ as the space of all linear operators mapping $\mathbb{R}^K$ to $\mathbb{H}^L$. Given two operators $\mathbfcal{X} = [\pmb{x}_{j}]_{j=1}^{K}$ and $\mathbfcal{Y} = [\pmb{y}_{j}]_{j=1}^{K}$ in $\mathbb{H}^{L \times K}$, the Frobenius inner product is defined as  
$$\langle \mathbfcal{X}, \mathbfcal{Y} \rangle_{\mathbb{F}} = \sum_{j=1}^{K} \langle \pmb{x}_{j}, \pmb{y}_{j} \rangle_{\mathbb{H}^{L}},$$
with the associated norm given by $\Vert \cdot \Vert_{\mathbb{F}}$.

\begin{corollary}[$\mathcal{H}$SVD]\label{crl_FSVD}
    Let $\mathbfcal{X}\in\mathbb{H}^{L\times K}$ be a finite-rank linear operator from $\mathbb{R}^K$ to $\mathbb{H}^L$. Then there exist orthonormal systems $\{\pmb{u}_k\}_{k=1}^{r}\subset \mathbb{R}^K$ and $\{\pmb{\psi}_k\}_{k=1}^{r}\subset \mathbb{H}^L$, together with nonincreasing positive scalars $\{\lambda_k\}_{k=1}^{r}$, such that
	\begin{equation*}\label{FSVD_trj}
		\mathbfcal{X} = \sum_{k=1}^{r}\sqrt{\lambda_k}\,(\pmb{u}_k\otimes \pmb{\psi}_k),
	\end{equation*}
    where $r$ is the rank of $\mathbfcal{X}$.
\end{corollary}

In this work, we refer to the decomposition in Corollary~\ref{crl_FSVD} as the $\mathcal{H}$SVD of an operator $\mathbfcal{X}\in \mathbb{H}^{L\times K}$. In the $\mathcal{H}$SSA framework, $\mathbfcal{X}$ corresponds to the trajectory operator obtained from the embedded $\mathcal{H}$TS. The corollary shows that this trajectory operator can be decomposed into a finite sum of rank-one operators, each determined by an eigentriple $\left(\sqrt{\lambda_k},\pmb{u}_k,\pmb{\psi}_k\right)$. Here, $\pmb{u}_k$ is the right singular vector in $\mathbb{R}^K$, and $\pmb{\psi}_k$ is the left singular element in $\mathbb{H}^L$. This decomposition is the Hilbert-space analogue of the matrix SVD used in classical SSA.

\subsubsection{$\mathcal{H}$SSA Algorithm}\label{HSSA_algo}
Consider an $\mathcal{H}$TS of length $N$, denoted by 
$\pmb{y}_N=(y_1,y_2,\ldots,y_N)$, where each observation $y_j$ belongs to a Hilbert space $\mathbb{H}$. For a chosen window length $L$ satisfying $1<L<N/2$, set $K=N-L+1$ and define
\begin{equation}\label{llag}
    \pmb{x}_j = \left(y_j, y_{j+1}, \ldots, y_{j+L-1}\right),\qquad j=1,\ldots,K.
\end{equation}
Each $\pmb{x}_j \in \mathbb{H}^L$ is the $j$-th $L$-lagged vector associated with the original $\mathcal{H}$TS. These lagged vectors embed the time series into a product Hilbert space and capture its local temporal structure over consecutive windows of length $L$.

The $\mathcal{H}$SSA algorithm consists of two main stages, each with two steps. The first stage is the embedding and decomposition stage. In the embedding step, the lagged vectors in \eqref{llag} are used to construct the trajectory operator $\mathbfcal{X}:\mathbb{R}^K\rightarrow \mathbb{H}^L$, whose range is spanned by $\{\pmb{x}_j\}_{j=1}^K$. In the decomposition step, this trajectory operator is decomposed into rank-one operators through its $\mathcal{H}$SVD. Equivalently, the leading rank-one approximation is obtained by solving
\begin{equation}\label{minfxn}
\min_{\pmb{u},\pmb{\psi}:\Vert\pmb{\psi}\Vert_{\mathbb{H}^L}=1} 
\Vert \mathbfcal{X} - \pmb{u}\otimes\pmb{\psi}\Vert_{\mathbb{F}}^2, 
\end{equation}
where $\pmb{u}\in\mathbb{R}^K$ is the right singular vector and $\pmb{\psi}\in\mathbb{H}^L$ is the corresponding left singular element of the finite-rank trajectory operator $\mathbfcal{X}$.

The second stage of the $\mathcal{H}$SSA algorithm consists of grouping and reconstruction. In the grouping step, the rank-one operators obtained from the $\mathcal{H}$SVD are partitioned into subsets, with each subset representing a distinct pattern in the $\mathcal{H}$TS, such as trend, oscillatory behavior, or residual variation. This step is guided by exploratory diagnostics based on the eigentriples, including scree plots of the singular values and plots of the corresponding left and right singular elements. After grouping, the rank-one operators within each subset are summed to form grouped trajectory operators. In the reconstruction step, these grouped operators are transformed back into the time-series domain, yielding additive reconstructed components of the original $\mathcal{H}$TS.

\begin{itemize}
     \item[] \textbf{Stage 1: Embedding and Decomposition.}
     \begin{itemize}
         \item[] \textbf{Step 1: Embedding.}
         The trajectory operator $\mathbfcal{X}\in\mathbb{H}^{L\times K}$ is defined by
         \begin{equation*}\label{tra_op}
             \mathbfcal{X}\pmb{a} := \sum_{j=1}^{K} a_j \pmb{x}_j,
             \qquad \pmb{a}=(a_1,\ldots,a_K)^{\top}\in\mathbb{R}^K .
         \end{equation*}
         The operator $\mathbfcal{X}$ is bounded and linear, with range $R(\mathbfcal{X}) = \mathrm{span}\{\pmb{x}_1,\ldots,\pmb{x}_K\}$. Hence $\dim\{R(\mathbfcal{X})\}=r\leq K$, so $\mathbfcal{X}$ is a finite-rank trajectory operator.

         \item[] \textbf{Step 2: Decomposition.}
         Since $\mathbfcal{X}$ is finite rank, it is compact. Therefore, by the $\mathcal{H}$SVD in Corollary~\ref{crl_FSVD}, the trajectory operator admits the decomposition
         \begin{equation}\label{decomp}
             \mathbfcal{X} = \sum_{k=1}^{r}\sqrt{\lambda_k}\,\pmb{u}_k\otimes\pmb{\psi}_k = \sum_{k=1}^{r}\mathbfcal{X}_k,
         \end{equation}
         where each $\mathbfcal{X}_k=\sqrt{\lambda_k}\,\pmb{u}_k\otimes\pmb{\psi}_k$ is a rank-one operator.
     \end{itemize}

     \item[] \textbf{Stage 2: Grouping and Reconstruction.}
     \begin{itemize}
         \item[] \textbf{Step 3: Grouping.}
         The rank-one operators are partitioned into groups, with each group representing a distinct behavior or pattern in the $\mathcal{H}$TS. Let $\{I_1,I_2,\ldots,I_m\}$ be a partition of the index set $\{1,\ldots,r\}$. For each group $I_q$, define
         $$\mathbfcal{X}_{I_q} = \sum_{k\in I_q}\mathbfcal{X}_k.$$
         Then the trajectory operator can be written as
         \begin{equation*}
             \mathbfcal{X} = \mathbfcal{X}_{I_1} + \mathbfcal{X}_{I_2} + \cdots + \mathbfcal{X}_{I_m}.
         \end{equation*}

         \item[] \textbf{Step 4: Reconstruction.}
         The goal of reconstruction is to recover an $\mathcal{H}$TS component $\tilde{\pmb{y}}_N^{\,q}$ from each grouped operator $\mathbfcal{X}_{I_q}$. Since $\mathbfcal{X}_{I_q}$ need not have the Hankel structure required of a valid trajectory operator, it is first projected onto the closed subspace $\mathbb{H}^{L\times K}_H$ of Hankel operators. Let
         $$\tilde{\mathbfcal{X}}_{I_q} = \pmb{\Pi}_H\mathbfcal{X}_{I_q},$$
         where $\pmb{\Pi}_H:\mathbb{H}^{L\times K}\rightarrow \mathbb{H}^{L\times K}_H$ is the orthogonal projection. Equivalently, $\tilde{\mathbfcal{X}}_{I_q}$ is the unique element of $\mathbb{H}^{L\times K}_H$ satisfying
         $$\Vert\mathbfcal{X}_{I_q} - \tilde{\mathbfcal{X}}_{I_q}\Vert_{\mathbb{F}}^2 \leq \Vert\mathbfcal{X}_{I_q} - \tilde{\mathbfcal{Z}}\Vert_{\mathbb{F}}^2, \qquad \tilde{\mathbfcal{Z}}\in\mathbb{H}^{L\times K}_H$$
         \citep[see Theorem 3.2.3 of][]{shalit2017}. The reconstructed component is then obtained by applying the inverse trajectory mapping,
         $$\tilde{\pmb{y}}_N^{\,q} = \mathbfcal{T}^{-1}\left(\pmb{\Pi}_H\mathbfcal{X}_{I_q}\right).$$
     \end{itemize}
\end{itemize}

\subsection{Equivalent SSA and SSA Extensions in $\mathcal{H}$SSA}
\subsubsection{Univariate Scalar Time Series}
We first establish the equivalence between classical SSA for univariate scalar time series and $\mathcal{H}$SSA for univariate $\mathcal{H}$TS. In $\mathcal{H}$SSA, the embedding step constructs a trajectory operator $\mathbfcal{X}:\mathbb{R}^K\rightarrow\mathbb{H}^L$, which is then decomposed using $\mathcal{H}$SVD. In classical SSA, the corresponding object is the trajectory matrix $\pmb{X}:\mathbb{R}^K\rightarrow\mathbb{R}^L$, which is decomposed using the usual matrix SVD. Thus, when $\mathbb{H}=\mathbb{R}$, the product space $\mathbb{H}^L$ reduces to $\mathbb{R}^L$, the trajectory operator reduces to the classical trajectory matrix, and $\mathcal{H}$SVD reduces to matrix SVD. The grouping and reconstruction steps in classical SSA are therefore recovered as special cases of the corresponding steps in $\mathcal{H}$SSA.

\subsubsection{Multivariate Scalar Time Series}

For multivariate scalar time series, MSSA can be viewed within the $\mathcal{H}$SSA framework through appropriate choices of the underlying Hilbert space. Consider $p$ univariate time series $\pmb{y}^{(k)} = \{y_j^{(k)}\}_{j=1, \ldots, N}^{k=1, \ldots, p}$. The standard implementation of MSSA is horizontal MSSA (HMSSA), in which the component trajectory matrices are concatenated horizontally to form a matrix of size $L\times Kp$, or equivalently an operator $\pmb{X}_{H}:\mathbb{R}^{Kp}\rightarrow \mathbb{R}^{L}$. From the $\mathcal{H}$SSA perspective, HMSSA corresponds to treating each component series as scalar-valued, with $\mathbb{H}=\mathbb{R}$, and combining the resulting scalar trajectory operators through horizontal concatenation.

Vertical MSSA (VMSSA), proposed by \cite{mahmoudvand2013mssa}, instead stacks the component trajectory matrices vertically, giving an operator $\pmb{X}_{V}:\mathbb{R}^{K}\rightarrow \mathbb{R}^{Lp}$. This formulation corresponds more directly to $\mathcal{H}$SSA by writing each observation as
$$\pmb{y}_j=\left(y_j^{(1)},\ldots,y_j^{(p)}\right)^{\top}\in \mathbb{R}^p,$$
and taking $\mathbb{H}=\mathbb{R}^p$. Then the lagged vectors belong to $\mathbb{H}^L=(\mathbb{R}^p)^L$, so the VMSSA trajectory matrix is the finite-dimensional representation of the $\mathcal{H}$SSA trajectory operator. Thus, both HMSSA and VMSSA can be interpreted within the operator framework of $\mathcal{H}$SSA, with VMSSA arising naturally from the choice $\mathbb{H}=\mathbb{R}^p$.

\subsubsection{Univariate Functional Time Series}
Univariate functional time series also arise as a special case of $\mathcal{H}$SSA. Let $\mathbb{H}=\mathbfcal{L}^2([0,1])$ be the Hilbert space of square-integrable functions on $[0,1]$. In $\mathcal{F}$SSA, each observation is a function in $\mathbb{H}$, and the embedding step constructs a trajectory operator $\mathbfcal{X}:\mathbb{R}^K \rightarrow \mathbb{H}^L$. This operator is then decomposed using functional SVD, denoted by $\mathcal{F}$SVD \citep{haghbin2021}. From the present perspective, $\mathcal{F}$SVD is the $\mathcal{H}$SVD of the trajectory operator when $\mathbb{H}=\mathbfcal{L}^2([0,1])$. Thus, $\mathcal{F}$SSA is recovered as the functional-data version of $\mathcal{H}$SSA, and its grouping and reconstruction steps follow the same operator-based structure.

\section{Regularization Techniques}
In this section, we develop the regularization framework for $\mathcal{H}$SSA. We begin with the penalized SVD formulation for a matrix $\pmb{X}$, referred to as regularized SVD (rSVD). This formulation is then extended to the trajectory operator $\mathbfcal{X}$ in the $\mathcal{H}$SVD setting, leading to regularized $\mathcal{H}$SVD, denoted by r$\mathcal{H}$SVD. Finally, we describe how r$\mathcal{H}$SVD is incorporated into the $\mathcal{H}$SSA framework to obtain regularized methods for specific forms of $\mathcal{H}$TS.

\subsection{Preliminary}
\subsubsection{Regularized SVD}\label{rsvd}
Regularized SVD (rSVD) extends the standard matrix SVD by incorporating a penalty term into the decomposition. This modification is useful for improving stability, reducing overfitting, and encouraging smooth or structured singular vectors. To motivate the formulation, consider the problem of approximating a matrix $\pmb{X}\in\mathbb{R}^{m\times n}$ by a rank-one matrix. Such an approximation can be written as $\pmb{u}\pmb{v}^{\top}$, where $\pmb{u}\in\mathbb{R}^{m}$ and $\pmb{v}\in\mathbb{R}^{n}$. The standard rank-one approximation problem is then expressed as
$$\Vert \pmb{X}-\pmb{u}\pmb{v}^{\top}\Vert_{\mathbb{F}}^2.$$
In rSVD, regularization is introduced by adding a penalty term to the rank-one approximation problem. The general penalized objective can be written as
\begin{equation*}\label{grSVD}
 \Vert \pmb{X} - \pmb{u}\pmb{v}^{\top} \Vert_{\mathbb{F}}^2 + P_{\alpha}(\pmb{u},\pmb{v}),
\end{equation*}
where $P_{\alpha}(\pmb{u},\pmb{v})$ is a penalty term chosen to impose desired structural properties on the singular vectors, such as smoothness. Following the roughness-penalized formulation of \cite{huang2008}, we penalize the right singular vector $\pmb{v}$ and consider
\begin{equation}\label{RSVD}
 \Vert \pmb{X} - \pmb{u}\pmb{v}^{\top} \Vert_{\mathbb{F}}^2 + \alpha \pmb{u}^{\top}\pmb{u}\, \pmb{v}^{\top}\pmb{\Omega}\pmb{v},
\end{equation}
where $\pmb{\Omega}$ is a nonnegative definite penalty matrix and $\alpha>0$ is a smoothing tuning parameter. The quantity $\pmb{v}^{\top}\pmb{\Omega}\pmb{v}$ measures the roughness of the right singular vector $\pmb{v}$, so larger values are penalized more heavily. This regularization encourages smoother singular vectors and improves the stability of the decomposition. The smoothing parameter $\alpha$ may be selected using cross-validation or generalized cross-validation criteria, following the approach used for regularized FPCA in \cite{huang2008}.

\subsubsection{Regularized $\mathcal{H}$SVD}
We now extend rSVD from matrices to the trajectory operator $\mathbfcal{X}$ in the $\mathcal{H}$SVD framework. The penalized rank-one approximation of $\mathbfcal{X}$ is obtained by adding a regularization term to the objective in \eqref{minfxn}, yielding
\begin{equation*}\label{gphsvd}
    \min_{\pmb{u},\pmb{\psi}:\Vert\pmb{\psi}\Vert_{\pmb{\alpha}}=1}\Vert \mathbfcal{X} - \pmb{u}\otimes\pmb{\psi}\Vert_{\mathbb{F}}^2 + \mathcal{P}_{\pmb{\alpha}}(\pmb{u},\pmb{\psi}) .
\end{equation*}
In this study, we specify a roughness penalty for $\mathcal{F}$TS data. In this setting, the left singular element $\pmb{\psi}=(\psi_1,\ldots,\psi_L)\in\mathbb{H}^L$ consists of $L$ functions, and regularization is used to encourage smoothness across these functional components. Motivated by the roughness-penalized formulation of \cite{huang2008}, we penalize the left singular element and consider
\begin{equation}\label{phsvd}
    \min_{\pmb{u},\pmb{\psi}:\Vert\pmb{\psi}\Vert_{\pmb{\alpha}}=1}\Vert \mathbfcal{X} - \pmb{u}\otimes\pmb{\psi}\Vert_{\mathbb{F}}^2 + \pmb{u}^{\top}\pmb{u}\sum_{\ell=1}^{L}\alpha_\ell\Vert \mathcal{D}^2 \psi_{\ell} \Vert_{\mathbb{H}}^2.
\end{equation}
Here, $\mathcal{D}^2$ denotes the second derivative operator and 
$\pmb{\alpha}=(\alpha_1,\ldots,\alpha_L)$ is the vector of smoothing tuning parameters. The penalty measures the roughness of the left singular functions and encourages a smoother regularized low-rank approximation of the trajectory operator.

The smoothing parameters in r$\mathcal{H}$SVD control the balance between fidelity to the trajectory operator and smoothness of the left singular functions. Motivated by the regularized multivariate FPCA framework of \cite{Zhao2024}, these parameters may be selected using cross-validation or generalized cross-validation within the r$\mathcal{H}$SVD step.

To make the constraint $\Vert\pmb{\psi}\Vert_{\pmb{\alpha}}=1$ in \eqref{phsvd} precise, we define the corresponding Sobolev space and inner product. Let
$$W^{2} = \left\{x: x \text{ and } x' \text{ are absolutely continuous on } \tau,\quad x''\in \mathbb{H}\right\}.$$
For $x,y\in W^{2}$, define the roughness bilinear form
$$[x,y]_{\mathbb{H}} = \langle x'',y''\rangle_{\mathbb{H}}.$$
Following \cite{Silverman1996}, this bilinear form corresponds to the usual second-derivative roughness penalty. For a smoothing parameter $\alpha_{\ell}>0$, define
$$\langle x,y\rangle_{\alpha_{\ell}} = \langle x,y\rangle_{\mathbb{H}} + \alpha_{\ell}[x,y]_{\mathbb{H}}.$$
Since each component of the lagged vector is defined on the same domain $\tau$, let $\mathbb{W}^{2}=(W^{2})^{L}$ denote the Cartesian product of $L$ copies of $W^{2}$. For $\pmb{x},\pmb{y}\in\mathbb{W}^{2}$ and $\pmb{\alpha}=(\alpha_1,\ldots,\alpha_L)$, define
$$\langle \pmb{x},\pmb{y}\rangle_{\pmb{\alpha}} = \sum_{\ell=1}^{L} \langle x_{\ell},y_{\ell}\rangle_{\alpha_{\ell}}, \qquad \Vert\pmb{x}\Vert_{\pmb{\alpha}} = \left(\sum_{\ell=1}^{L}\Vert x_{\ell}\Vert_{\alpha_{\ell}}^2\right)^{1/2}.$$

Let $\mathcal{R}:W^2\rightarrow \mathbb{H}$ denote the second-derivative operator, $\mathcal{R}x=x''$, and let $\mathcal{Q}=\mathcal{R}^*\mathcal{R}$ denote the associated fourth-order roughness operator. Next, we define the operator $\mathbfcal{S}_{\pmb{\alpha}}: \mathbb{H}^L \rightarrow \mathbb{H}^L$, as $\mathbfcal{S}_{\pmb{\alpha}} = \diag(\mathcal{S}_{\alpha_1},\mathcal{S}_{\alpha_2}, \dots, \mathcal{S}_{\alpha_L})$, where each $\mathcal{S}_{\alpha_{\ell}} = (\mathcal{I} + \alpha_{\ell}\mathcal{Q})^{-\frac{1}{2}}$, with $\alpha_{\ell} >0 \; \textrm{for} \; \ell =1,2, \dots, L.$ Each operator $\mathcal{S}_{\alpha_\ell}$ is bounded, linear, and self-adjoint on $\mathbb{H}$, with range contained in $W^2$. Following \cite{Silverman1996}, we refer to $\mathbfcal{S}_{\pmb{\alpha}}$ as the half-smoothing operator.

Using the half-smoothing operator $\mathbfcal{S}_{\pmb{\alpha}}$, the penalized optimization problem in \eqref{phsvd} can be rewritten as an equivalent unpenalized problem under a transformed representation. This reformulation is useful because it connects r$\mathcal{H}$SVD to the standard $\mathcal{H}$SVD applied to a smoothed version of the trajectory operator. The result is summarized in the following corollary.

\begin{corollary}\label{col2}
Let $\mathbfcal{S}_{\pmb{\alpha}}$ be the half-smoothing operator defined above, and let $\tilde{\mathbfcal{X}} = \mathbfcal{S}_{\pmb{\alpha}}\mathbfcal{X}$. Then the penalized optimization problem in \eqref{phsvd} is equivalent to the unpenalized problem
\begin{equation}\label{trans_hsvd}
\min_{\pmb{u},\tilde{\pmb{\psi}}:\Vert\tilde{\pmb{\psi}}\Vert_{\mathbb{H}^L}=1} \Vert\tilde{\mathbfcal{X}} - \pmb{u}\otimes\tilde{\pmb{\psi}} \Vert_{\mathbb{F}}^2.
\end{equation}
If $(\hat{\pmb{u}},\hat{\tilde{\pmb{\psi}}})$ solves \eqref{trans_hsvd}, then the corresponding solution to \eqref{phsvd} is given by $\hat{\pmb{\psi}} = \mathbfcal{S}_{\pmb{\alpha}}\hat{\tilde{\pmb{\psi}}}.$
\end{corollary}

\begin{proof}
Let $\tilde{\pmb{\psi}} = \mathbfcal{S}_{\pmb{\alpha}}^{-1}\pmb{\psi}$. Since $\mathbfcal{S}_{\pmb{\alpha}}$ is self-adjoint and positive, the penalized norm satisfies $\Vert \pmb{\psi}\Vert_{\pmb{\alpha}} = \Vert \tilde{\pmb{\psi}}\Vert_{\mathbb{H}^L}$. Moreover,
$$\langle \pmb{x}_j,\pmb{\psi}\rangle_{\mathbb{H}^L} = \left\langle \mathbfcal{S}_{\pmb{\alpha}}\pmb{x}_j, \tilde{\pmb{\psi}} \right\rangle_{\mathbb{H}^L}.$$
Therefore, after expanding the objective in \eqref{phsvd}, the penalized problem differs from \eqref{trans_hsvd} only by a constant that does not depend on $\pmb{u}$ or $\tilde{\pmb{\psi}}$. Hence both optimization problems have the same minimizers under the transformation $\pmb{\psi}=\mathbfcal{S}_{\pmb{\alpha}}\tilde{\pmb{\psi}}$.
\end{proof}
The solutions $\hat{\pmb{u}}$ and $\hat{\tilde{\pmb{\psi}}}$ in Corollary~\ref{col2} are obtained by applying the standard $\mathcal{H}$SVD to the transformed trajectory operator $\tilde{\mathbfcal{X}}$. Thus, r$\mathcal{H}$SVD can be implemented as an ordinary $\mathcal{H}$SVD after smoothing the trajectory operator through $\mathbfcal{S}_{\pmb{\alpha}}$.

\subsection{Regularized $\mathcal{H}$SSA}
We develop regularized $\mathcal{H}$SSA by replacing the standard $\mathcal{H}$SVD in the decomposition step of $\mathcal{H}$SSA with r$\mathcal{H}$SVD. This modification introduces smoothness directly into the decomposition of the trajectory operator. In the following, we describe this regularized framework for $\mathcal{F}$TS represented in two forms: as multivariate scalar time series and as basis-expanded functional observations.

\subsubsection{Regularized $\mathcal{H}$SSA for Multivariate Scalar Time Series}
For multivariate scalar time series, the trajectory operator in $\mathcal{H}$SSA has a finite\hyp{}dimensional matrix representation, corresponding to the trajectory matrix used in MSSA. Regularization can therefore be introduced by replacing the usual matrix SVD in the MSSA decomposition step with rSVD. Specifically, rSVD is applied to the trajectory matrix obtained from the embedding step, leading to regularized MSSA, denoted by rMSSA. Since rSVD is the finite-dimensional counterpart of r$\mathcal{H}$SVD, rMSSA can be viewed as a special case of the r$\mathcal{H}$SSA framework.

\subsubsection{Regularized $\mathcal{H}$SSA for Univariate $\mathcal{H}$TS}
For univariate $\mathcal{H}$TS data, regularization is incorporated into $\mathcal{H}$SSA by replacing the standard $\mathcal{H}$SVD in the decomposition step with r$\mathcal{H}$SVD. Specifically, after the embedding step constructs the trajectory operator $\mathbfcal{X}:\mathbb{R}^K\rightarrow\mathbb{H}^L$, the rank-one components are obtained from the penalized formulation in \eqref{phsvd} rather than from the ordinary $\mathcal{H}$SVD. This yields regularized $\mathcal{H}$SSA, denoted by r$\mathcal{H}$SSA, which encourages structural regularity of singular elements while retaining the operator-based structure of $\mathcal{H}$SSA. When $\mathbb{H}=\mathbfcal{L}^2(\tau)$ and the observations are univariate functional time series, r$\mathcal{H}$SSA reduces to regularized $\mathcal{F}$SSA, denoted by r$\mathcal{F}$SSA. In this case, the regularization promotes smooth singular functions and smoother reconstructed functional components, helping to reduce the influence of high-frequency noise in the extracted $\mathcal{F}$TS patterns.

\section{Implementation Strategy}
In practical applications, $\mathcal{H}$TS observations are typically recorded at a finite set of grid points and are subject to measurement noise. For functional time series, we model the observed data as
$$y_{ij} = x_j(s_i) + \epsilon_{ij}, \quad i=1, \dots , n, \; \textrm{and} \; j = 1,\ldots, N,$$ 
where $x_j$ is the underlying smooth function for the $j$-th observation, $s_i\in\tau$ denotes the $i$-th grid point, and $\epsilon_{ij}$ represents measurement error. We assume that the errors $\epsilon_{ij}$ are independent and identically distributed random variables with mean zero. The observed univariate $\mathcal{H}$TS can then be arranged as a data matrix, with each column corresponding to one time-indexed observation and each row corresponding to a grid point.

For practical implementation, we focus on $\mathcal{F}$TS data as a specific form of $\mathcal{H}$TS. Let $\{\nu_i\}_{i\in\mathbb{N}}$ be a known basis system for $\mathbb{H}$, and define the finite-dimensional subspace $\mathbb{H}_d := \textrm{span}\{ \nu_i\}_{i=1}^d \subseteq \mathbb{H}$. Each observation $y_j\in\mathbb{H}_d$ can then be represented as
\begin{equation}\label{fts}
    y_j(t) = \sum_{i=1}^{d} c_{i,j}\nu_i(t) = \pmb{\nu}(t)^{\top}\pmb{c}_j,\qquad j=1,\ldots,N,
\end{equation}
where $\pmb{c}_j=(c_{1,j},\ldots,c_{d,j})^{\top}\in\mathbb{R}^d$ and $\pmb{\nu}(t)=(\nu_1(t),\ldots,\nu_d(t))^{\top}$. Similarly, for $\eta_j(t)=\pmb{\nu}(t)^{\top}\pmb{b}_j$ with $\pmb{b}_j\in\mathbb{R}^d$, the inner product in $\mathbb{H}$ is $\langle y_j, \eta_j \rangle_{\mathbb{H}} = \pmb{c}_j^{\top}\pmb{G}_{\pmb{\nu}}\pmb{b}_j$, where $\pmb{G}_{\pmb{\nu}} = [\langle \nu^l , \nu^k \rangle_{\mathbb{H}}]_{l,k=1}^d$ is the Gram matrix associated with the basis system.

Since each lagged vector contains $L$ functional observations, it belongs to the product space $\mathbb{H}_d^L$ equipped with the inner product inherited from $\mathbb{H}^L$. To construct a basis for $\mathbb{H}_d^L$, define the quotient and remainder indices $q_k$ and $r_k$ by
\begin{equation}\label{quotient}
k=(q_k-1)L+r_k,\qquad 1\leq r_k\leq L,\quad 1\leq q_k\leq d,
\end{equation}
for $k=1,\ldots,Ld$. Let $\pmb{\phi}_k\in\mathbb{H}_d^L$ be the vector whose components are zero except for the $r_k$-th component, which is equal to $\nu_{q_k}$. Then $\{\pmb{\phi}_k\}_{k=1}^{Ld}$ forms a basis for $\mathbb{H}_d^L$. Each lagged vector $\pmb{x}_j$, defined in \eqref{llag}, can therefore be represented as
\begin{equation*}
    \pmb{x}_j = \sum_{i=1}^{Ld} b_{ij}\pmb{\phi}_i = \pmb{\Phi}\pmb{b}_j, \quad j=1,\ldots, K,
\end{equation*}
where $\pmb{\Phi}:\mathbb{R}^{Ld}\rightarrow\mathbb{H}_d^L$ is the linear map generated by the basis elements $\pmb{\phi}_1,\ldots,\pmb{\phi}_{Ld}$. The coefficient vector is
\begin{equation*}
    \pmb{b}_j = (c_{1j}, \ldots, c_{1,j+L-1},c_{2j}, \ldots, c_{2,j+L-1},\ldots, c_{d,j+L-1})^{\top}.
\end{equation*}
The trajectory operator $\mathbfcal{X}:\mathbb{R}^K\rightarrow\mathbb{H}_d^L$ is then given by
\begin{equation*}
\mathbfcal{X}\pmb{a}=\sum_{j=1}^K a_j\pmb{x}_j = \sum_{j=1}^K a_j\pmb{\Phi}\pmb{b}_j = \pmb{\Phi}\pmb{B}\pmb{a}, \qquad \pmb{a}\in\mathbb{R}^K,  
\end{equation*} 
where $\pmb{B} = \begin{bmatrix}\pmb{b}_1 & \cdots & \pmb{b}_K\end{bmatrix}\in\mathbb{R}^{Ld\times K}$. Thus, using Theorem 3 of \cite{haghbin2021}, the finite-dimensional matrix representation of the trajectory operator is $\pmb{X} = \pmb{G}^{1/2}\pmb{B}$, where $\pmb{G}=\pmb{G}_{\nu}\otimes \pmb{I}_L$ is the Gram matrix associated with the basis $\{\pmb{\phi}_k\}_{k=1}^{Ld}$ in $\mathbb{H}_d^L$.

For the penalized trajectory operator, we first express the product half-smoothing operator in the finite-dimensional basis $\{\pmb{\phi}_k\}_{k=1}^{Ld}$.
\begin{lemma}\label{lem3}
Let $\{\pmb{\phi}_k\}_{k=1}^{Ld}$ be the basis of $\mathbb{H}_d^L$ defined above, and let $\pmb{G} = \left[\langle \pmb{\phi}_k,\pmb{\phi}_{k^*}\rangle_{\mathbb{H}^L}\right]_{k,k^*=1}^{Ld}$ be the corresponding Gram matrix. Suppose $\pmb{D} = \left[[\pmb{\phi}_k,\pmb{\phi}_{k^*}]_{\mathbb{H}^L}\right]_{k,k^*=1}^{Ld}$ is the matrix associated with the second-derivative roughness bilinear form, and let $\pmb{I}_{\pmb{\alpha}}$ denote the diagonal matrix containing the component-specific smoothing parameters. Then the finite-dimensional matrix representation of the product half-smoothing operator $\mathbfcal{S}_{\pmb{\alpha}}$ is $\pmb{S_{\alpha}} = (\pmb{G} + \pmb{I_{\alpha} D})^{-\frac{1}{2}}$.
\end{lemma}
\begin{proof}
Since
    \begin{align*}
        \pmb{S}_{\pmb{\alpha}}^{-2} &= [\langle{\pmb{\phi}_k},  \mathbfcal{S}_{\pmb{\alpha}}^{-2}\pmb{\phi}_{k^*}\rangle_{\mathbb{H}^L}]_{k,k^* = 1}^{Ld} \\
        &= [\langle{\pmb{\phi}_k},  \pmb{\phi}_{k^*}\rangle_{\pmb{\alpha}}]_{k, k^* = 1}^{Ld} \\
        &= \pmb{G} + \pmb{ I_{\alpha} D},
    \end{align*}
 we have  $\pmb{S_{\alpha}}$ = $(\pmb{G} + \pmb{ I_{\alpha} D})^{-\frac{1}{2}}$. 
\end{proof}
From Corollary \ref{col2} and equation \eqref{fts}, each $\tilde{\psi}_j$ and $\tilde{x}_j$ can be represented as $\tilde{\psi}_j = \pmb{\nu}(t)^{\top}\tilde{\pmb{b}}_j$, and $\tilde{x}_j = \pmb{\nu}(t)^{\top}\tilde{\pmb{c}}_j$ respectively. 
The inner product of $\tilde{\pmb{\psi}}\in\mathbb{H}_d^L$ can be written as $\left\langle \tilde{\pmb{\psi}}, \tilde{\pmb{\psi}} \right\rangle_{\mathbb{H}^L} = \tilde{\pmb{b}}^{\top}\pmb{G}\tilde{\pmb{b}},$ where $\tilde{\pmb{b}}\in\mathbb{R}^{Ld}$ is the coefficient vector of $\tilde{\pmb{\psi}}$ with respect to the product-space basis $\{\pmb{\phi}_k\}_{k=1}^{Ld}$. Also, since $\tilde{\pmb{\psi}}=\mathbfcal{S}_{\pmb{\alpha}}^{-1}\pmb{\psi}$, we have $\left\langle \tilde{\pmb{\psi}}, \tilde{\pmb{\psi}} \right\rangle_{\mathbb{H}^L} = \pmb{b}^{\top}\pmb{S}_{\pmb{\alpha}}^{-2}\pmb{b}$. By equating the two expressions for the inner product, $\tilde{\pmb{b}}^{\top} \pmb{G}\tilde{\pmb{b}}= \pmb{b}^{\top}\pmb{S}_{\pmb{\alpha}}^{-2}\pmb{b}$, we obtain $\tilde{\pmb{b}} = \pmb{G}^{-\frac{1}{2}}\pmb{S}_{\pmb{\alpha}}^{-1}\pmb{b}.$ 
Thus, the transformed coefficient matrix is $\tilde{\pmb{B}} = \pmb{G}^{-\frac{1}{2}}\pmb{S}_{\pmb{\alpha}}^{-1} \pmb{B}.$ Using Theorem 3 of \cite{haghbin2021}, the matrix representation of the transformed trajectory operator is $\tilde{\pmb{X}} = \pmb{G}^{\frac{1}{2}}\tilde{\pmb{B}}.$ After applying the ordinary matrix SVD to $\tilde{\pmb{X}}$, the coefficient vector of the corresponding regularized left singular element is recovered by $\pmb{b} = \pmb{S}_{\pmb{\alpha}}\pmb{G}^{1/2}\tilde{\pmb{b}}$, where $\tilde{\pmb{b}}=\pmb{G}^{-1/2}\pmb{v}$ and $\pmb{v}$ is the left singular vector of $\tilde{\pmb{X}}$.

For implementation purposes, assume that each observation lies in the finite-dimensional subspace $\mathbb{H}_d$. Then the r$\mathcal{H}$SVD objective in \eqref{phsvd} admits an equivalent finite-dimensional representation. Let $\pmb{\psi}=\pmb{\Phi}\pmb{b}$, where $\pmb{b}\in\mathbb{R}^{Ld}$ is the coefficient vector of the left singular element. Then the objective in \eqref{phsvd} can be written as
\begin{equation} \label{min_rec_err_frep}
\tr(\pmb{B}^{\top}\pmb{G}\pmb{B}) - 2\pmb{u}^{\top}\pmb{B}^{\top}\pmb{G}\pmb{b} + (\pmb{u}^{\top}\pmb{u})(\pmb{b}^{\top}\pmb{G}\pmb{b}) + (\pmb{u}^{\top}\pmb{u})(\pmb{b}^{\top}\pmb{I}_{\pmb{\alpha}}\pmb{D}\pmb{b}).
\end{equation}
Here, $\pmb{G}$ is the Gram matrix associated with the basis $\{\pmb{\phi}_k\}_{k=1}^{Ld}$, $\pmb{D}$ is the corresponding roughness matrix, and $\pmb{I}_{\pmb{\alpha}}$ contains the component-specific smoothing parameters.

\begin{corollary} \label{col3}
Let $\uh{\pmb{B}} = \pmb{G}^{\frac{1}{2}}\pmb{B}, \; \uh{\pmb{b}} = \pmb{G}^{\frac{1}{2}}\pmb{b},\; {\pmb{\Omega}} = \pmb{G}^{-\frac{1}{2}}\pmb{I}_{\pmb{\alpha}}\pmb{D}\pmb{G}^{-\frac{1}{2}}$. Then, minimizing the expression in \eqref{min_rec_err_frep} is equivalent to minimizing the following: 
\begin{equation*} \label{min_rec_err_Cfrep}
    \Vert\uh{\pmb{B}}-\uh{\pmb{b}}\pmb{u}^{\top}\Vert_{F}^2 + (\pmb{u}^{\top}\pmb{u})\uh{\pmb{b}}^{\top}{\pmb{\Omega}}\uh{\pmb{b}}.
\end{equation*}
\end{corollary}

\begin{proof}
Using $\uh{\pmb{B}}=\pmb{G}^{1/2}\pmb{B}, \uh{\pmb{b}}=\pmb{G}^{1/2}\pmb{b},$ we have
$$
\begin{aligned}
\Vert\uh{\pmb{B}}-\uh{\pmb{b}}\pmb{u}^{\top}\Vert_F^2 &=
\Vert\pmb{G}^{1/2}\left(\pmb{B}-\pmb{b}\pmb{u}^{\top}\right)\Vert_F^2  \\
&= \tr\left[(\pmb{B}-\pmb{b}\pmb{u}^{\top})^{\top}\pmb{G}(\pmb{B}-\pmb{b}\pmb{u}^{\top})\right]  \\
&= \tr(\pmb{B}^{\top}\pmb{G}\pmb{B})-2\pmb{u}^{\top}\pmb{B}^{\top}\pmb{G}\pmb{b}+(\pmb{u}^{\top}\pmb{u})(\pmb{b}^{\top}\pmb{G}\pmb{b}).
\end{aligned}
$$
Thus, the first three terms in \eqref{min_rec_err_frep} are equal to $\Vert\uh{\pmb{B}}-\uh{\pmb{b}}\pmb{u}^{\top}\Vert_F^2$. Moreover, since $\pmb{b}=\pmb{G}^{-1/2}\uh{\pmb{b}}$, the penalty term becomes
$$\pmb{b}^{\top}\pmb{I}_{\pmb{\alpha}}\pmb{D}\pmb{b} = \uh{\pmb{b}}^{\top}\pmb{G}^{-1/2}\pmb{I}_{\pmb{\alpha}}\pmb{D}\pmb{G}^{-1/2}\uh{\pmb{b}} = \uh{\pmb{b}}^{\top}\pmb{\Omega}\uh{\pmb{b}}.$$
Combining these expressions gives the stated equivalent objective.
\end{proof}

\subsection{Data-Adaptive SSA ($\mathcal{D}$SSA)}
We introduce data-adaptive SSA ($\mathcal{D}$SSA) as an extension of $\mathcal{H}$SSA in which the basis elements are constructed empirically from the observed data rather than chosen from a fixed pre-specified basis system. This data-driven representation is intended to capture the dominant structure of the $\mathcal{H}$TS using a reduced set of basis elements, thereby improving computational efficiency while retaining the main features of the observed process.

Let $\pmb{Y}= [y_{ij}]_{i=1,\dots,n}^{j=1,\dots,N} \in \mathbb{R}^{n \times N}$ denote the observed data matrix. We decompose $\pmb{Y}$ using the matrix SVD,
\begin{equation}\label{svddata}
    \pmb{Y} = \pmb{U}\pmb{\Sigma}\pmb{V}^{\top},
\end{equation}
where $\pmb{U}$, $\pmb{\Sigma}$, and $\pmb{V}$ contain the left singular vectors, singular values, and right singular vectors, respectively. The first $d_{\mathcal{D}}$ left singular vectors are then used as empirical basis elements for representing the observed time series. Consequently, each observation can be approximated by a linear combination of these data-adaptive basis elements, and the remaining steps of the $\mathcal{H}$SSA procedure are applied using this empirical basis representation.

\subsubsection{Regularized $\mathcal{D}$SSA (r$\mathcal{D}$SSA)}\label{reDSSA}
Although $\mathcal{D}$SSA provides a data-adaptive representation of $\mathcal{H}$TS and can reduce the dimension of the problem, the empirical basis elements obtained from the SVD of the observed data matrix are not necessarily smooth. This lack of smoothness can affect the interpretability of the basis elements and the reconstructed components, especially for functional time series. To address this limitation, we introduce regularized $\mathcal{D}$SSA, denoted by r$\mathcal{D}$SSA. In this approach, rSVD is applied to the discrete data matrix in \eqref{svddata} when constructing the empirical basis elements. Motivated by regularization methods for FPCA \citep{huang2008, maadooliat2015integrating}, r$\mathcal{D}$SSA produces smoother and more interpretable data-adaptive basis elements while retaining the reduced representation of $\mathcal{D}$SSA.

A key distinction between r$\mathcal{D}$SSA and r$\mathcal{H}$SSA is the stage at which regularization is applied. In r$\mathcal{H}$SSA, including rMSSA and r$\mathcal{F}$SSA as special cases, regularization is introduced after the embedding step, during the decomposition of the trajectory operator or its finite-dimensional matrix representation. In contrast, r$\mathcal{D}$SSA applies regularization at the outset, when the empirical basis elements are extracted directly from the observed data matrix in \eqref{svddata}. This earlier use of regularization produces basis elements that are both data-adaptive and smooth, improving interpretability while preserving the reduced representation provided by $\mathcal{D}$SSA.

\subsection{Parameter Selection}\label{sec:param}
Parameter selection is organized sequentially according to the
construction of the method. For $\mathcal{D}$SSA, the empirical
basis dimension $d_D$ is first specified to obtain a reduced
representation of the observations before embedding. In
practice, this dimension can be guided by an elbow in the
singular-value scree plot of the observed curve matrix or by a
prespecified cumulative proportion of its total squared
singular values, following standard dimension-selection
principles in principal component analysis
\citep{jolliffe2002principal}. These criteria concern the
empirical representation and are distinct from selecting the
trajectory components retained for reconstruction.

The window length $L$ is then specified using standard SSA
considerations, including the series length, relevant
periodicities, and separability of the components of interest
\citep{golyandina2018singular}. Scree plots and $w$-correlations
can help assess the resulting decompositions and grouping
choices across candidate window lengths
\citep{golyandina2018singular}. For r$\mathcal{H}$SSA, GCV
provides a practical criterion for selecting $\alpha$
conditional on the chosen representation and window length,
as used in the Callcenter application (Section \ref{sim.real}).

\section{Forecasting}
Forecasting is a central objective in time series analysis and is an important component of the $\mathcal{H}$SSA framework. In classical SSA, forecasting is commonly developed through linear recurrent formulas (LRFs), which provide a nonparametric mechanism for continuing extracted signal components beyond the observed period \citep{golyandina2001}. Building on these ideas and the functional SSA forecasting framework of \cite{trinka2023}, we develop two forecasting procedures for time series in Hilbert spaces: $\mathcal{H}$SSA recurrent forecasting and $\mathcal{H}$SSA vector forecasting.

\subsection{SSA Forecasting of Time Series in Hilbert Space}\label{HSSA forecast}
In $\mathcal{H}$SSA forecasting, the grouping step is adapted to separate the extracted components into signal and residual parts. Instead of grouping rank-one operators only according to similar behavior, as in the standard $\mathcal{H}$SSA procedure, the eigentriples are divided into informative and non-informative subsets. Let $\mathcal{B}$ denote the index set of informative components and let $\mathcal{B}^{c}$ denote its complement. The corresponding signal and residual trajectory operators are defined by
$$ \mathbfcal{X}_s = \sum_{k\in\mathcal{B}} \sqrt{\lambda_k}\pmb{u}_k \otimes \pmb{\psi}_k,  
\quad \text{and} \quad \mathbfcal{X}_n = \sum_{k\in\mathcal{B}^{c}} \sqrt{\lambda_k}\pmb{u}_k \otimes \pmb{\psi}_k,$$
where $\mathbfcal{X}_s,\mathbfcal{X}_n:\mathbb{R}^{K}\rightarrow\mathbb{H}^{L}$. Here, $\mathbfcal{X}_s$ represents the signal component and $\mathbfcal{X}_n$ represents the residual component. Thus, the trajectory operator can be decomposed as $\mathbfcal{X} = \mathbfcal{X}_s + \mathbfcal{X}_n$.

In the reconstruction step of $\mathcal{H}$SSA forecasting, only the signal trajectory operator $\mathbfcal{X}_s$ is retained. This operator is first projected onto the subspace of Hankel trajectory operators, yielding its orthogonal projection $\tilde{\mathbfcal{X}}_s$. The reconstructed signal series is then obtained by applying the inverse trajectory mapping, $\tilde{\pmb{y}}_N = \mathbfcal{T}^{-1}(\tilde{\mathbfcal{X}}_s)$, where $\mathbfcal{T}: \mathbb{H}^N \rightarrow \mathbb{H}^{L \times K}_H$ denotes the bijective trajectory operator.

We use the following notation throughout Section~\ref{HSSA forecast}. For any $\pmb{x}=(x_1,\ldots,x_L)\in\mathbb{H}^L$, let 
$$\pmb{x}^{\nabla}=(x_1,\ldots,x_{L-1})\in\mathbb{H}^{L-1}, \qquad \pmb{x}^{\Delta} = (x_2,\ldots,x_L)\in\mathbb{H}^{L-1},$$
denote the vectors formed by removing the last and first components of $\pmb{x}$, respectively. We also define
$$\mathbb{L}=\operatorname{span}\{\pmb{\psi}_k\}_{k=1}^q, \qquad \mathbb{L}^{\nabla} = \operatorname{span}\{\pmb{\psi}_k^{\nabla}\}_{k=1}^q,$$ 
where $q\leq r$ is the number of eigentriples included in the informative index set $\mathcal{B}$. Finally, for each $k$, let ${\pi}_k\in\mathbb{H}$ denote the last component of the $k$th left singular element $\pmb{\psi}_k\in\mathbb{H}^L$.

The following theorem and corollary provide the theoretical foundation for the $\mathcal{H}$SSA recurrent and vector forecasting algorithms. These results are adapted from \cite{trinka2023} and rely on the compact-operator framework developed in \cite{golyandina2001}. The proofs of the results in this section follow from standard arguments for compact operators and from the results in \cite{golyandina2001}, \cite{trinka2023}, and \cite{weidmann1980}.

The forecasting results below follow from the corresponding results for $\mathcal{F}$SSA in \citet{trinka2023}. Specifically, Theorem~\ref{T1} and Corollary~\ref{C1} correspond to Lemma~S1 and Corollary~S1 in their supplementary material, respectively; Theorem~\ref{T2} corresponds to their Theorem~1; and Propositions~\ref{prop:5.4} and~\ref{prop:yL_vector} correspond to their Propositions~1 and~2, respectively. Under the stated assumptions, the same arguments apply in the present Hilbert-space setting, since they rely on inner products, finite-dimensional signal subspaces, and orthogonal projections rather than properties specific to $L^2$. We therefore refer readers to these results and their proofs rather than reproduce them here.

\begin{theorem}\label{T1}
Let $\mathbb{E} = \{(0,\ldots,0,x)\in\mathbb{H}^L: x\in\mathbb{H},\ x\neq 0\}$ denote the set of nonzero vectors in $\mathbb{H}^L$ whose only nonzero component is the last one. Define the operator $\mathbfcal{V}:\mathbb{H}\rightarrow\mathbb{H}$ by $\mathbfcal{V} = \sum_{k=1}^{q}{\pi}_k\otimes{\pi}_k$. If $\mathbb{E}\cap\mathbb{L}=\emptyset$, then
$$\|\mathbfcal{V}\| = \sup_{\|x\|_{\mathbb{H}}=1}\|\mathbfcal{V}(x)\|_{\mathbb{H}}<1,$$
where $\|\cdot\|$ denotes the operator norm for bounded linear operators from $\mathbb{H}$ to $\mathbb{H}$.
\end{theorem}

\begin{corollary}\label{C1}
Under the conditions of Theorem~\ref{T1}, the Neumann series $\sum_{k=0}^{\infty}\mathbfcal{V}^{k}$ converges in operator norm. Consequently, the inverse operator $(\mathbfcal{I}-\mathbfcal{V})^{-1}: \mathbb{H} \rightarrow \mathbb{H}$ exists, where $\mathbfcal{I}:\mathbb{H}\rightarrow\mathbb{H}$ denotes the identity operator, and is given by
$$(\mathbfcal{I}-\mathbfcal{V})^{-1} = \sum_{k=0}^{\infty}\mathbfcal{V}^{k}.$$
\end{corollary}
We next define the extended series $\pmb{g}_{N+M} = (g_1,\ldots,g_N,g_{N+1},\ldots,g_{N+M})\in \mathbb{H}^{N+M}$. In the $\mathcal{H}$SSA recurrent and vector forecasting algorithms, the first $N$ elements are initialized from the reconstructed signal series $\tilde{\pmb{y}}_N$, while the objective is to forecast the future values $(g_{N+1},\ldots,g_{N+M})$.

\subsubsection{$\mathcal{H}$SSA Recurrent Forecasting Algorithm}\label{HSSA Rforecast}
\begin{theorem}\label{T2}
Suppose that the conditions of Theorem~\ref{T1} hold. Then, for any $\pmb{y}=(y_1,\ldots,y_L)\in\mathbb{L}$, the last component $y_L\in\mathbb{H}$ can be represented as
$$y_L = \sum_{\ell=1}^{L-1}\mathbfcal{A}_{\ell}y_{\ell},$$
where $\mathbfcal{A}_{\ell}:\mathbb{H}\rightarrow\mathbb{H}$ is defined by $\mathbfcal{A}_{\ell} = \sum_{k=1}^{q}\psi_{\ell,k}\otimes(\mathbfcal{I}-\mathbfcal{V})^{-1}{\pi}_k$, and $\psi_{\ell,k}$ denotes the $\ell$th component of the $k$th left singular element $\pmb{\psi}_k$.
\end{theorem}
Theorem~\ref{T2} leads directly to the recurrent forecasting algorithm for $\mathcal{H}$SSA. The first $N$ elements of the extended series are initialized by the reconstructed signal series, and the subsequent $M$ values are generated recursively using the linear operators $\mathbfcal{A}_{\ell}$:
\begin{algorithm}[!h]
    \caption{Recurrent forecasting algorithm for $\mathcal{H}$SSA.}
    \label{algoRF}
    $$g_j = \begin{cases} \tilde{y}_j, & j=1,\ldots,N, \\[4pt]
    \sum_{\ell=1}^{L-1}\mathbfcal{A}_{\ell}g_{j+\ell-L}, & j=N+1,\ldots,N+M. \end{cases}$$
\end{algorithm}

\subsubsection{$\mathcal{H}$SSA Vector Forecasting Algorithm}\label{HSSA Vforecast}
The $\mathcal{H}$SSA vector forecasting algorithm extends the recurrent forecasting approach by propagating whole trajectory vectors rather than individual future observations. The goal is to construct a linear operator $\mathbfcal{G}:\mathbb{L}\rightarrow\mathbb{L}$ such that, for each $\pmb{x}\in\mathbb{L}$, the shifted vector $\pmb{x}^{\Delta}\in\mathbb{H}^{L-1}$ is approximated by an element of $\mathbb{L}^{\nabla}$. Specifically, let $\pmb{y}^{\nabla}=\pmb{\Pi}\pmb{x}^{\Delta}$, where $\pmb{\Pi}$ is the orthogonal projection from $\mathbb{H}^{L-1}$ onto $\mathbb{L}^{\nabla}$. The vector $\pmb{y}\in\mathbb{L}$ is then defined by $\pmb{y}=\mathbfcal{G}\pmb{x}$. The projection operator $\pmb{\Pi}$ is characterized in the following proposition.

\begin{proposition}\label{prop:5.4}
Suppose that the conditions of Theorem~\ref{T1} hold. Define
    \begin{equation*}
        \pmb{\Pi} = \mathbfcal{P}^{\nabla}[(\mathbfcal{P}^{\nabla})^*\mathbfcal{P}^{\nabla}]^{-1}(\mathbfcal{P}^{\nabla})^*,
    \end{equation*}
where $\mathbfcal{P}^{\nabla}:\mathbb{R}^{q}\rightarrow\mathbb{H}^{L-1}$ and its adjoint $(\mathbfcal{P}^{\nabla})^*:\mathbb{H}^{L-1}\rightarrow\mathbb{R}^{q}$ are given by
$$\mathbfcal{P}^{\nabla}(\pmb{a}) = \sum_{k=1}^{q}a_k\pmb{\psi}_k^{\nabla}, \qquad (\mathbfcal{P}^{\nabla})^*(\pmb{v}) = \big[\langle \pmb{v},\pmb{\psi}_1^{\nabla}\rangle_{\mathbb{H}^{L-1}}, \ldots, \langle \pmb{v},\pmb{\psi}_q^{\nabla}\rangle_{\mathbb{H}^{L-1}}\big]^{\top}.$$
Then $\pmb{\Pi}$ is the orthogonal projection from $\mathbb{H}^{L-1}$ onto $\mathbb{L}^{\nabla}$.
\end{proposition}
We next use Theorem~\ref{T2} to determine the last component of $\pmb{y}=\mathbfcal{G}\pmb{x}$. Since $\pmb{y}^{\nabla}=\pmb{\Pi}\pmb{x}^{\Delta}$, the following proposition gives the corresponding recurrence relation.

\begin{proposition}\label{prop:yL_vector}
Under the conditions of Theorem~\ref{T1}, the last component of 
$\pmb{y}$ is given by
    \begin{equation*}
        y_L = \sum_{\ell=1}^{L-1} \mathbfcal{A}_{\ell} x_{\ell}^{\Delta},
    \end{equation*}
where $x_{\ell}^{\Delta}$ denotes the $\ell$th component of 
$\pmb{x}^{\Delta}\in\mathbb{H}^{L-1}$.
\end{proposition}
It follows that the linear operator $\mathbfcal{G}:\mathbb{L}\rightarrow\mathbb{L}$ is given by
$$\mathbfcal{G}\pmb{x} := \begin{pmatrix} \pmb{\Pi}\pmb{x}^{\Delta} \\[2mm] \sum_{\ell=1}^{L-1} \mathbfcal{A}_{\ell}x_{\ell}^{\Delta}\end{pmatrix},\qquad\pmb{x}\in\mathbb{L}.$$
The first $L-1$ components of $\mathbfcal{G}\pmb{x}$ are therefore obtained by projecting the shifted vector $\pmb{x}^{\Delta}$ onto $\mathbb{L}^{\nabla}$, while the last component is determined by the recurrence relation in Proposition~\ref{prop:yL_vector}.

Next, define $\pmb{x}_j^s=\mathbfcal{X}_s\pmb{e}_j$, $j=1,\ldots,K$, where $\{\pmb{e}_j\}_{j=1}^{K}$ denotes the standard basis of $\mathbb{R}^K$. Thus, $\{\pmb{x}_j^s\}_{j=1}^{K}$ are the signal lagged vectors associated with the signal trajectory operator $\mathbfcal{X}_s$. The $\mathcal{H}$SSA vector forecasting algorithm is then given as follows.

\begin{algorithm}[!h]
    \caption{Vector forecasting algorithm for $\mathcal{H}$SSA.}\label{algorithm6}
    \begin{algorithmic}[1]
        \State Define the sequence of lagged vectors
        $$\pmb{W}_j = \begin{cases}\pmb{x}_j^s, & j=1,\ldots,K, \\[4pt]\mathbfcal{G}\pmb{W}_{j-1}, & j=K+1,\ldots,K+M. \end{cases}$$
        \State Form the trajectory operator $\mathbfcal{W}:\mathbb{R}^{K+M}\rightarrow\mathbb{H}^{L}$ whose range is spanned by $\{\pmb{W}_j\}_{j=1}^{K+M}$.
        \State Apply Hankelization to $\mathbfcal{W}$, as in the reconstruction step of $\mathcal{H}$SSA, to obtain the extended series $\pmb{g}_{N+M}$.
    \end{algorithmic}
\end{algorithm}

\section{Simulation and Empirical Data Studies}\label{sim.real}
In this section, MSSA, $\mathcal{F}$SSA, and $\mathcal{D}$SSA are collectively referred to as $\mathcal{H}$SSA-based models. Their regularized counterparts, rMSSA, r$\mathcal{F}$SSA, and r$\mathcal{D}$SSA, are collectively referred to as r$\mathcal{H}$SSA-based models. We evaluate the performance of the proposed $\mathcal{H}$SSA-based and r$\mathcal{H}$SSA-based methods, together with the associated forecasting algorithms, through both simulation experiments and empirical data analyses.

\subsection{Simulation}
The simulation study is designed to assess two aspects of performance: the reconstruction accuracy of the $\mathcal{H}$SSA-based and r$\mathcal{H}$SSA-based models, and the predictive accuracy of the recurrent and vector forecasting algorithms.

We generate synthetic $\mathcal{H}$TS data of lengths $N\in\{200,500,1000\}$, observed at $n=200$ equally spaced grid points over $[0,1]$. The data are generated from 
\begin{equation}\label{simueqn}
Y_j(s_i) = m_j(s_i)+X_j(s_i),\qquad s_i\in[0,1], \quad i=1,\ldots,n, \quad j=1,\ldots,N,
\end{equation}
where
\begin{equation*}\label{simpereqn}
m_j(s_i) = \kappa j + \exp(s_i^2)\cos(2\pi\omega j) + \cos(4\pi s_i)\sin(2\pi\omega j).
\end{equation*}
The parameter $\kappa\in\{0,0.02\}$ controls the trend component, whereas the final two terms in $m_j(s_i)$ introduce periodic variation with frequency $\omega\in\{0,0.2\}$. The stochastic component is generated independently at each grid point according to $X_j(s_i)\sim \mathcal{N}(0,\sigma^2)$, where $\sigma\in\{0.2,0.5,0.8\}$.

The discretized observations in \eqref{simueqn} are arranged as a data matrix and used directly in MSSA and rMSSA. For $\mathcal{D}$SSA and r$\mathcal{D}$SSA, the first 20 singular vectors obtained from the SVD and regularized SVD of this data matrix, respectively, are used as data-adaptive basis elements to approximate $Y_j$, with $d_D=20$ chosen following
the guidelines in Section~\ref{sec:param}. For $\mathcal{F}$SSA and r$\mathcal{F}$SSA, we use 190 cubic B-spline basis functions to represent the discretized observations as functional curves.

\subsubsection{Reconstruction}
To evaluate reconstruction accuracy, we compute the root mean square error (RMSE) between the true signal component and its reconstruction:
\begin{equation}
\operatorname{RMSE} = \left\{\frac{1}{Nn}\sum_{j=1}^{N}\sum_{i=1}^{n}\left[m_j(s_i)-\hat{Y}_j(s_i)\right]^2\right\}^{1/2}.
\end{equation}
Here, $\hat{Y}_j(s_i)$ denotes the reconstructed value obtained from MSSA, $\mathcal{F}$SSA, $\mathcal{D}$SSA, or their regularized counterparts. Each simulation setting is replicated 100 times, and Table~\ref{Tab1} reports the average RMSE, with simulation standard deviations shown in parentheses and scaled by $10^{-3}$.

\begin{table}[!b]
\centering
\noindent\adjustbox{max width=\textwidth}{
\begin{tabular}{ccc|ccc|ccc|ccc}
  \hline
   \multicolumn{3}{c|}{} & \multicolumn{3}{c|}{$\mathcal{H}$SSA} & \multicolumn{3}{c|}{Regularized $\mathcal{H}$SSA} & \multicolumn{3}{c}{Regularization $ \rightarrow \mathcal{H}$SSA} \\
 $\sigma$ & Structure & N & MSSA & $\mathcal{F}$SSA & $\mathcal{D}$SSA & rMSSA & r$\mathcal{F}$SSA &  r$\mathcal{D}$SSA & r$\rightarrow$ MSSA & r$\rightarrow \mathcal{F}$SSA & r$\rightarrow \mathcal{D}$SSA \\  
  \hline
  \multirow{9}{*}{0.2} & \multirow{3}{*}{Periodic} & 200 & 0.015(1.90) & 0.015(1.95) & 0.014(1.58) & 0.015(2.06) & 0.010(2.97) & 0.010(2.55) & 0.010(1.74) & 0.010(1.72) & 0.010(1.58) \\ 
  &  & 500 & 0.010(2.93) & 0.010(2.91) & 0.010(5.06) & 0.010(2.49) & 0.009(3.93) & 0.010(3.48) & 0.010(3.99) & 0.010(3.98) & 0.010(5.06) \\ 
  & & 1000 & 0.006(3.41) & 0.006(3.33) & 0.006(3.29) & 0.007(3.79) & 0.008(4.06) & 0.010(4.23) & 0.010(3.52) & 0.010(3.51) & 0.010(3.29) \\
  \cline{2-12}
  & \multirow{3}{*}{Trend} & 200 & 0.150(0.33) & 0.150(0.36) & 0.150(0.33) & 0.150(0.33) & 0.150(0.36) & 0.150(0.34) & 0.150(0.33) & 0.150(0.35) & 0.150(0.33) \\ 
  &  & 500 & 0.201(0.90) & 0.201(0.99) & 0.201(0.91) & 0.201(0.91) & 0.201(0.97) & 0.201(0.95) & 0.201(0.92) & 0.201(0.96) & 0.201(0.91) \\
  &  & 1000 & 0.219(0.34) & 0.219(0.34) & 0.219(0.31) & 0.219(0.34) & 0.219(0.44) & 0.219(0.41) & 0.219(0.33) & 0.219(0.39) & 0.219(0.31) \\
  \cline{2-12}
  & \multirow{3}{*}{Mixed} & 200 & 0.095(1.63) & 0.095(1.66) & 0.094(1.70) & 0.095(1.56) & 0.093(2.38) & 0.093(2.29) & 0.093(1.67) & 0.093(1.70) & 0.093(1.70) \\
  &  & 500 & 0.068(2.52) & 0.068(2.75) & 0.068(2.47) & 0.068(2.54) & 0.068(3.40) & 0.068(3.22) & 0.068(2.62) & 0.068(2.69) & 0.068(2.47) \\
  &  & 1000 & 0.049(1.52) & 0.049(1.34) & 0.049(1.42) & 0.049(1.51) & 0.049(1.47) & 0.049(1.45) & 0.049(1.51) & 0.049(1.52) & 0.049(1.42) \\  
  \hline
  \multirow{9}{*}{0.5} & \multirow{3}{*}{Periodic} & 200 & 0.038(4.76) & 0.038(4.90) & 0.036(3.91) & 0.038(4.80) & 0.017(6.72) & 0.017(6.25) & 0.017(4.34) & 0.017(4.30) & 0.017(3.91) \\
  &  & 500 & 0.025(7.30) & 0.025(7.27) & 0.024(1.24) & 0.025(6.83) & 0.014(1.11) & 0.014(8.88) & 0.014(9.88) & 0.014(9.85) & 0.014(1.24) \\
  &  & 1000 & 0.016(8.52) & 0.016(8.34) & 0.016(7.74) & 0.016(8.91) & 0.011(1.03) & 0.012(1.11) & 0.012(8.44) & 0.012(8.42) & 0.012(7.74) \\ 
  \cline{2-12}
  & \multirow{3}{*}{Trend} & 200 & 0.152(0.80) & 0.152(0.81) & 0.152(0.77) & 0.152(0.80) & 0.150(0.76) & 0.150(0.74) & 0.150(0.74) & 0.150(0.81) & 0.150(0.77) \\
  &  & 500 & 0.202(3.26) & 0.202(3.48) & 0.202(2.36) & 0.202(3.27) & 0.201(2.39) & 0.201(2.27) & 0.201(2.42) & 0.201(2.52) & 0.201(2.36) \\ 
  &  & 1000 & 0.219(0.75) & 0.219(0.75) & 0.219(0.56) & 0.219(0.75) & 0.219(1.11) & 0.219(1.06) & 0.219(0.63) & 0.219(0.78) & 0.219(0.56) \\
  \cline{2-12}
  & \multirow{3}{*}{Mixed} & 200 & 0.103(2.66) & 0.103(2.60) & 0.102(2.92) & 0.103(2.53) & 0.094(5.46) & 0.094(5.35) & 0.094(2.78) & 0.094(2.86) & 0.094(2.92) \\ 
  &  & 500 & 0.075(6.00) & 0.075(6.73) & 0.074(5.19) & 0.075(5.98) & 0.070(8.35) & 0.070(8.02) & 0.070(6.19) & 0.070(6.52) & 0.070(5.19) \\ 
  &  & 1000 & 0.052(3.02) & 0.052(2.70) & 0.052(1.62) & 0.052(3.09) & 0.049(3.28) & 0.049(3.15) & 0.049(2.75) & 0.049(2.74) & 0.049(1.62) \\
   \hline
  \multirow{9}{*}{0.8} & \multirow{3}{*}{Periodic} & 200 & 0.060(7.62) & 0.060(7.87) & 0.057(6.21) & 0.060(7.63) & 0.026(9.63) & 0.025(9.24) & 0.025(6.93) & 0.025(6.87) & 0.025(6.21) \\ 
  &  & 500 & 0.039(11.6) & 0.039(11.6) & 0.038(19.6) & 0.039(11.2) & 0.019(18.6) & 0.019(14.6) & 0.020(15.7) & 0.019(15.7) & 0.019(19.6) \\ 
  &  & 1000 & 0.026(13.6) & 0.026(13.4) & 0.025(11.6) & 0.026(14.0) & 0.014(15.7) & 0.015(17.1) & 0.015(12.9) & 0.015(12.9) & 0.015(11.6) \\ 
  \cline{2-12}
  & \multirow{3}{*}{Trend} & 200 & 0.156(1.38) & 0.156(1.33) & 0.155(1.22) & 0.156(1.38) & 0.150(1.02) & 0.150(1.05) & 0.150(1.16) & 0.150(1.27) & 0.150(1.22) \\
  &  & 500 & 0.203(8.02) & 0.203(8.30) & 0.203(4.86) & 0.203(8.04) & 0.202(4.15) & 0.202(3.79) & 0.202(4.94) & 0.202(5.03) & 0.202(4.86) \\
  &  & 1000 & 0.220(1.28) & 0.220(1.28) & 0.220(0.89) & 0.220(1.28) & 0.220(1.84) & 0.219(1.77) & 0.219(0.98) & 0.219(1.17) & 0.219(0.89) \\
  \cline{2-12}
  & \multirow{3}{*}{Mixed} & 200 & 0.118(2.87) & 0.118(2.52) & 0.116(2.97) & 0.118(2.86) & 0.096(7.91) & 0.096(7.91) & 0.096(2.76) & 0.096(2.87) & 0.096(2.97) \\ 
  &  & 500 & 0.085(18.1) & 0.084(12.8) & 0.083(9.46) & 0.085(11.7) & 0.073(13.5) & 0.073(12.9) & 0.073(11.3) & 0.073(11.9) & 0.073(9.46) \\
  &  & 1000 & 0.058(6.31) & 0.057(6.12) & 0.057(3.48) & 0.056(6.45) & 0.050(4.65) & 0.050(4.30) & 0.050(5.62) & 0.050(5.57) & 0.050(3.48) \\  
   \hline
\end{tabular}
}
\caption{Average reconstruction RMSE for MSSA, $\mathcal{F}$SSA, $\mathcal{D}$SSA, and their regularized counterparts across simulated $\mathcal{H}$TS settings. Standard deviations based on 100 replications are reported in parentheses and scaled by $10^{-3}$.}
\label{Tab1}
\end{table}

For r$\mathcal{F}$SSA, preliminary simulations showed that the GCV criterion did not reliably select the smoothing parameter $\alpha$. Since the simulation setting provides access to the underlying signal-generating mechanism, we instead selected $\alpha$ by minimizing the reconstruction RMSE on independently generated test data for each simulation configuration. This oracle-type tuning was used only in the simulation study to assess the best attainable reconstruction performance under controlled conditions.

Table~\ref{Tab1} reports the average reconstruction RMSE for the $\mathcal{H}$SSA-based models across different noise levels, component structures, and time series lengths. The comparison includes MSSA, $\mathcal{F}$SSA, and $\mathcal{D}$SSA; their directly regularized counterparts, rMSSA, r$\mathcal{F}$SSA, and r$\mathcal{D}$SSA; and the sequentially regularized approaches. Overall, regularization improves reconstruction accuracy most clearly in settings with periodic structure, particularly as the noise level increases. The r$\mathcal{F}$SSA and r$\mathcal{D}$SSA methods often attain the smallest RMSE values in these cases, suggesting that smoothness regularization helps recover oscillatory signal components from noisy observations. In the trend-only settings, however, the RMSE values are generally larger and the benefits of regularization are less uniform. This indicates that reconstruction of the monotone trend component is more sensitive to the length of the series and the scale of the underlying signal. For mixed trend-periodic settings, regularization remains beneficial in many cases, although its improvement depends on the relative strength of the trend, periodic component, and noise level.

Sequential regularization, in which the data are first regularized before applying $\mathcal{H}$SSA, yields reconstruction performance that is broadly comparable to direct regularization within the $\mathcal{H}$SSA framework. In several settings, the sequential approach also provides modest improvements in stability, as reflected by smaller simulation standard deviations. The $\mathcal{D}$SSA-based methods, including their regularized variants, generally perform favorably relative to MSSA and $\mathcal{F}$SSA, highlighting the advantage of using \emph{data-adaptive} basis elements to capture the dominant structure of the underlying $\mathcal{H}$TS. Taken together, these findings suggest that both regularization and adaptive representations can improve $\mathcal{H}$SSA-based reconstruction, particularly in settings with higher noise levels or mixed trend-periodic structure.

\begin{table}[!b]
\centering
\noindent\adjustbox{max width=\textwidth}{
\begin{tabular}{ccr|rrr|rrr|rrr}
  \hline
  \multicolumn{3}{c|}{} & \multicolumn{3}{c|}{$\mathcal{H}$SSA} & \multicolumn{3}{c|}{Regularized $\mathcal{H}$SSA} & \multicolumn{3}{c}{Regularization $ \rightarrow \mathcal{H}$SSA} \\
 $\sigma$ & Structure & N & MSSA & $\mathcal{F}$SSA & $\mathcal{D}$SSA & rMSSA & r$\mathcal{F}$SSA &  r$\mathcal{D}$SSA & \scriptsize{r$\rightarrow$ MSSA} & \scriptsize{r$\rightarrow \mathcal{F}$SSA} & \scriptsize{r$\rightarrow \mathcal{D}$SSA} \\  
  \hline
  \multirow{9}{*}{0.2} & \multirow{3}{*}{Periodic} & 200 & 1.69 & 291.35 & 0.48 & 5302.08 & 6917.50 & 0.50 & 3.52 & 289.28 & 2.20 \\ 
  & & 500 & 8.66 & 318.61 & 0.68 & 5088.93 & 7057.24 & 0.72 & 10.56 & 312.33 & 4.00 \\
  & & 1000 & 28.13 & 353.01 & 0.85 & 5536.50 & 6955.70 & 1.00 & 31.74 & 369.79 & 6.46 \\
  \cline{2-12}
  & \multirow{3}{*}{Trend} & 200 & 1.93 & 289.32 & 0.47 & 4704.41 & 7516.39 & 0.49 & 3.79 & 292.71 & 2.11 \\
  &  & 500 & 9.28 & 309.19 & 0.69 & 5235.12 & 7488.06 & 0.71 & 10.55 & 307.99 & 3.53 \\ 
  & & 1000 & 28.16 & 354.10 & 0.85 & 5539.25 & 6952.04 & 0.98 & 31.76 & 365.21 & 6.47 \\ 
  \cline{2-12}
  & \multirow{3}{*}{Mixed} & 200 & 1.82 & 294.18 & 0.48 & 4985.22 & 7211.43 & 0.49 & 3.64 & 287.77 & 2.17 \\
  &  & 500 & 7.82 & 305.19 & 0.66 & 5380.87 & 7224.90 & 0.72 & 10.27 & 323.31 & 4.01 \\
  &  & 1000 & 30.85 & 363.30 & 1.04 & 5017.15 & 7677.52 & 1.10 & 33.20 & 351.18 & 6.98 \\
  \hline
  \multirow{9}{*}{0.5} & \multirow{3}{*}{Periodic} & 200 & 1.79 & 294.99 & 0.49 & 4641.21 & 6579.21 & 0.49 & 3.57 & 293.64 & 2.14 \\ 
  &  & 500 & 7.95 & 316.22 & 0.68 & 5320.51 & 7360.54 & 0.73 & 10.31 & 323.19 & 4.01 \\
  &  & 1000 & 30.66 & 355.80 & 0.84 & 5528.34 & 7402.77 & 0.96 & 32.49 & 386.48 & 6.34 \\
  \cline{2-12}
  & \multirow{3}{*}{Trend} & 200 & 2.09 & 294.42 & 0.48 & 5265.27 & 6981.88 & 0.50 & 3.87 & 289.32 & 2.22 \\ 
  &  & 500 & 9.56 & 323.63 & 0.72 & 4932.00 & 7232.99 & 0.72 & 11.25 & 308.51 & 3.44 \\ 
  &  & 1000 & 29.81 & 351.34 & 0.99 & 5108.42 & 7563.10 & 1.14 & 32.24 & 351.85 & 6.95 \\ 
  \cline{2-12}
  & \multirow{3}{*}{Mixed} & 200 & 1.72 & 298.70 & 0.51 & 5245.69 & 7316.27 & 0.52 & 3.50 & 288.92 & 2.24 \\
  &  & 500 & 8.78 & 318.72 & 0.70 & 4920.43 & 7005.88 & 0.73 & 10.60 & 315.20 & 4.01 \\
  &  & 1000 & 30.81 & 344.16 & 0.88 & 5441.58 & 7230.67 & 0.99 & 33.17 & 376.37 & 6.62 \\
  \hline
  \multirow{9}{*}{0.8} & \multirow{3}{*}{Periodic} & 200 & 1.79 & 290.34 & 0.50 & 5047.36 & 6867.18 & 0.51 & 3.49 & 290.63 & 2.16 \\
  &  & 500 & 10.01 & 327.44 & 0.73 & 4993.58 & 7578.71 & 0.75 & 11.68 & 308.70 & 3.89 \\ 
  &  & 1000 & 32.19 & 340.81 & 0.92 & 5178.74 & 7255.33 & 1.05 & 32.86 & 359.98 & 6.71 \\ 
  \cline{2-12}
  & \multirow{3}{*}{Trend} & 200 & 1.79 & 283.94 & 0.51 & 4681.92 & 7631.09 & 0.51 & 3.61 & 291.41 & 2.13 \\ 
  &  & 500 & 9.63 & 331.78 & 0.74 & 4975.09 & 7309.53 & 0.74 & 10.77 & 308.58 & 3.52 \\ 
  &  & 1000 & 31.11 & 346.19 & 0.91 & 5243.45 & 7459.99 & 1.00 & 32.38 & 367.07 & 6.58 \\ 
  \cline{2-12}
  & \multirow{3}{*}{Mixed} & 200 & 1.74 & 297.73 & 0.49 & 4648.55 & 6601.97 & 0.49 & 3.46 & 293.27 & 2.11 \\
  &  & 500 & 9.79 & 330.57 & 0.73 & 4902.21 & 7071.34 & 0.74 & 11.68 & 310.31 & 3.99 \\ 
  &  & 1000 & 27.85 & 364.03 & 0.87 & 5577.33 & 7438.03 & 0.97 & 31.63 & 395.21 & 6.49 \\ 
   \hline
\end{tabular}
}
\caption{Average execution time, in seconds, for $\mathcal{H}$SSA-based models and their regularized counterparts across simulated $\mathcal{H}$TS settings.}
\label{execT}
\end{table}

Table~\ref{execT} reports the average execution times for the methods summarized in Table~\ref{Tab1}. The computational cost varies substantially across models. Among the non-regularized methods, $\mathcal{F}$SSA requires considerably more time than MSSA and $\mathcal{D}$SSA, whereas $\mathcal{D}$SSA consistently has the lowest execution time. Direct regularization generally increases computational cost, particularly for rMSSA and r$\mathcal{F}$SSA, which are the most computationally demanding methods. In contrast, r$\mathcal{D}$SSA has execution times comparable to those of $\mathcal{D}$SSA, indicating that regularization within the data-adaptive representation adds little computational burden.

For all methods, execution time increases with the length of the $\mathcal{H}$TS, although the increase is most pronounced for methods based on fixed functional bases. The computational advantage of $\mathcal{D}$SSA is substantial: across the simulation settings, $\mathcal{D}$SSA is several hundred times faster than $\mathcal{F}$SSA. A similar pattern is observed among the regularized methods, where r$\mathcal{D}$SSA is orders of magnitude faster than r$\mathcal{F}$SSA while retaining competitive reconstruction accuracy. Sequential regularization also adds relatively little computational cost compared with direct regularization. Overall, these results identify $\mathcal{D}$SSA as the most computationally efficient representation and suggest that r$\mathcal{D}$SSA offers a favorable balance between reconstruction accuracy and computational scalability.

\subsubsection{Forecasting}

\begin{table}[!b]
    \centering
    \noindent\adjustbox{max width=.85\textwidth}{
    \begin{tabular}{ccc|cc|cc}
    \hline
     \multicolumn{3}{c|}{} & \multicolumn{2}{c|}{$\mathcal{D}$SSA} & \multicolumn{2}{c}{ Regularized $\mathcal{D}$SSA} \\
  {Structure} & Train & N & \scriptsize{Recurrent } & \scriptsize{Vector } & \scriptsize{Recurrent} & \scriptsize{Vector} \\
  \hline
 \multirow{6}{*}{Periodic}& \multirow{3}{*}{0.75}& 200 & 0.0678(1.71) & 0.0679(1.66) & \textbf{0.0297(2.86)} & 0.0301(2.62) \\
 &  & 500 & 0.0423(0.92) & 0.0427(0.84) & \textbf{0.0204(1.27)} & 0.0213(1.26) \\
 &  & 1000 & 0.0300(1.46) & 0.0306(1.45) & \textbf{0.0161(0.87)} & 0.0171(0.84) \\
 \cline{2-7}
 & \multirow{3}{*}{0.90} & 200 & 0.0609(2.13) & 0.0610(2.10) & \textbf{0.0259(2.49)} & 0.0265(2.41) \\
 &  & 500 & 0.0385(0.68) & 0.0389(0.40) & \textbf{0.0195(1.40)} & 0.0203(1.24) \\
 &  & 1000 & 0.0274(1.33) & 0.0280(1.26) & \textbf{0.0151(0.99)} & 0.0161(1.11) \\
 \hline
 \multirow{6}{*}{Trend} & \multirow{3}{*}{0.75} & 200 & 0.2076(9.46) & 0.1782(8.53) & 0.1969(8.93) & \textbf{0.1658(7.99)} \\
 &  & 500 & 0.2965(3.26) & 0.2457(3.71) & 0.2934(3.01) & \textbf{0.2420(3.39)} \\
 &  & 1000 & 0.3299(1.75) & 0.2709(1.61) & 0.3285(1.86) & \textbf{0.2692(1.75)} \\
 \cline{2-7}
 & \multirow{3}{*}{0.90} & 200 & 0.2440(10.5) & 0.2049(10.8) & 0.2361(10.3) & \textbf{0.1956(10.6)} \\
 &  & 500 & 0.3311(10.1) & 0.2744(8.73) & 0.3286(10.0) & \textbf{0.2714(8.59)} \\
 &  & 1000 & 0.3571(3.87) & 0.2928(3.15) & 0.3559(3.93) & \textbf{0.2913(3.25)} \\
  \hline  
 \multirow{6}{*}{Mixed} & \multirow{3}{*}{0.75} & 200  & 0.2577(8.39) & 0.2053(8.78) & 0.2391(8.14) & \textbf{0.1819(9.04)} \\
 &  & 500 & 0.2749(4.74) & 0.2036(5.28) & 0.2685(4.89) & \textbf{0.1950(5.50)} \\
 &  & 1000 & 0.2793(1.96) & 0.2018(1.73) & 0.2764(2.04) & \textbf{0.1978(1.89)} \\
 \cline{2-7}
  & \multirow{3}{*}{0.90} & 200 & 0.2809(13.9) & 0.2156(14.3) & 0.2660(14.2) & \textbf{0.1962(15.2)} \\
  &  & 500 & 0.2945(13.7) & 0.2173(13.7) & 0.2892(14.0) & \textbf{0.2103(14.2)} \\
 & & 1000 & 0.2946(4.70) & 0.2113(4.31) & 0.2921(4.76) & \textbf{0.2078(4.42)} \\
   \hline
    \end{tabular}
    }
    \caption{Average forecasting RMSE for recurrent and vector forecasting using $\mathcal{D}$SSA and r$\mathcal{D}$SSA across simulated $\mathcal{H}$TS settings. Standard deviations based on 100 replications are reported in parentheses and scaled by $10^{-3}$.}
    \label{ForecastHSSA}
\end{table}

We next evaluate the recurrent and vector forecasting algorithms using $\mathcal{D}$SSA and r$\mathcal{D}$SSA applied to the simulated data generated from \eqref{simueqn}. The simulations are conducted for time series lengths $N \in \{200, 500,\allowbreak 1000\}$, with window length $L=40$ and stochastic standard deviation $\sigma=0.8$. We consider training proportions of $0.75$ and $0.90$ and three component structures: periodic, trend-only, and mixed trend-periodic signals. Table~\ref{ForecastHSSA} reports the forecasting RMSE for recurrent and vector forecasting based on $\mathcal{D}$SSA and r$\mathcal{D}$SSA. The sequential approach r$\rightarrow\mathcal{D}$SSA was also examined but is omitted from the table because its results were nearly identical to those obtained from r$\mathcal{D}$SSA across the simulation settings. Each setting is replicated 100 times, and simulation standard deviations are reported in parentheses and scaled by $10^{-3}$.

Table~\ref{ForecastHSSA} shows that forecasting accuracy depends strongly on the underlying component structure. Periodic signals are forecast with substantially smaller RMSE values than trend-only or mixed trend-periodic signals, indicating that the trajectory structure extracted by $\mathcal{D}$SSA is particularly effective for oscillatory dynamics. In the periodic setting, forecasting accuracy improves as the time series length increases and as the training proportion increases from $0.75$ to $0.90$. Regularization provides a clear improvement in this setting, with r$\mathcal{D}$SSA producing markedly smaller RMSE values than $\mathcal{D}$SSA for both recurrent and vector forecasting. For trend-only and mixed signals, the forecasting errors are larger, reflecting the greater difficulty of extrapolating non-periodic structure, especially when the signal magnitude increases over time. In these settings, vector forecasting consistently outperforms recurrent forecasting, and r$\mathcal{D}$SSA yields modest but systematic improvements over $\mathcal{D}$SSA.

Overall, the simulation results demonstrate that both recurrent and vector forecasting are effective within the $\mathcal{D}$SSA and r$\mathcal{D}$SSA frameworks. The benefit of regularization is most evident for periodic signals and remains useful in several trend-only and mixed trend-periodic settings. Among the forecasting strategies, vector forecasting shows particular advantages when the signal contains a trend component, suggesting that propagating the full trajectory vector can better preserve the evolving structure of the $\mathcal{H}$TS.

\subsection{Empirical Data Study}
\subsubsection{Callcenter Data}\label{CCdata}
We analyze the Callcenter data, which have been studied previously using several functional data analysis and singular spectrum analysis approaches. Variants of FPCA have been used to examine the main modes of variation in these data \citep{huang2008, maadooliat2015integrating}. More recently, \cite{haghbin2021} applied $\mathcal{F}$SSA to the Callcenter data within an $\mathcal{F}$TS framework and identified dominant patterns associated with workdays and weekends. Their analysis showed that workday curves share broadly similar structures, whereas weekend curves exhibit distinct call-volume patterns.

\begin{figure}[!t]
\centering
\begin{subfigure}{\textwidth}
    \centering
    \includegraphics[width=.65\textwidth]{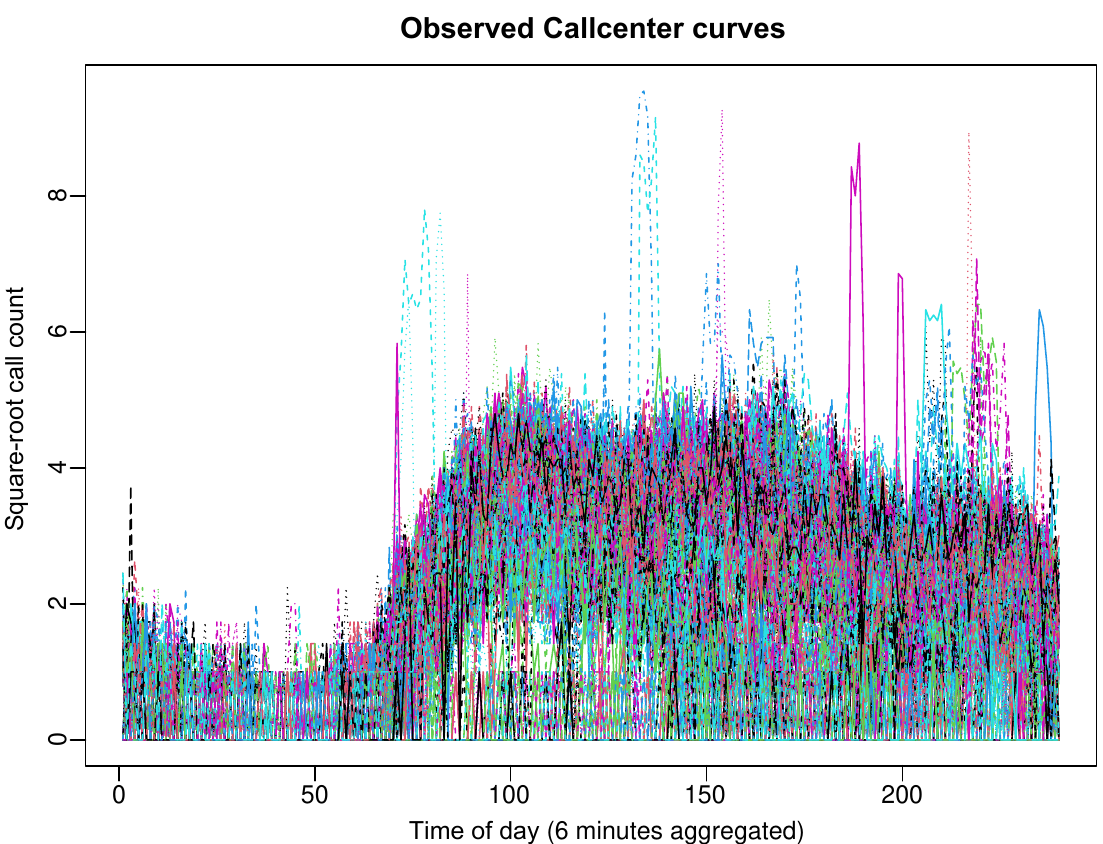}
    \caption{Observed Callcenter curves.}
    \label{fig:cc-observed}
\end{subfigure}
\begin{subfigure}{\textwidth}
    \centering
    \includegraphics[width=\textwidth]{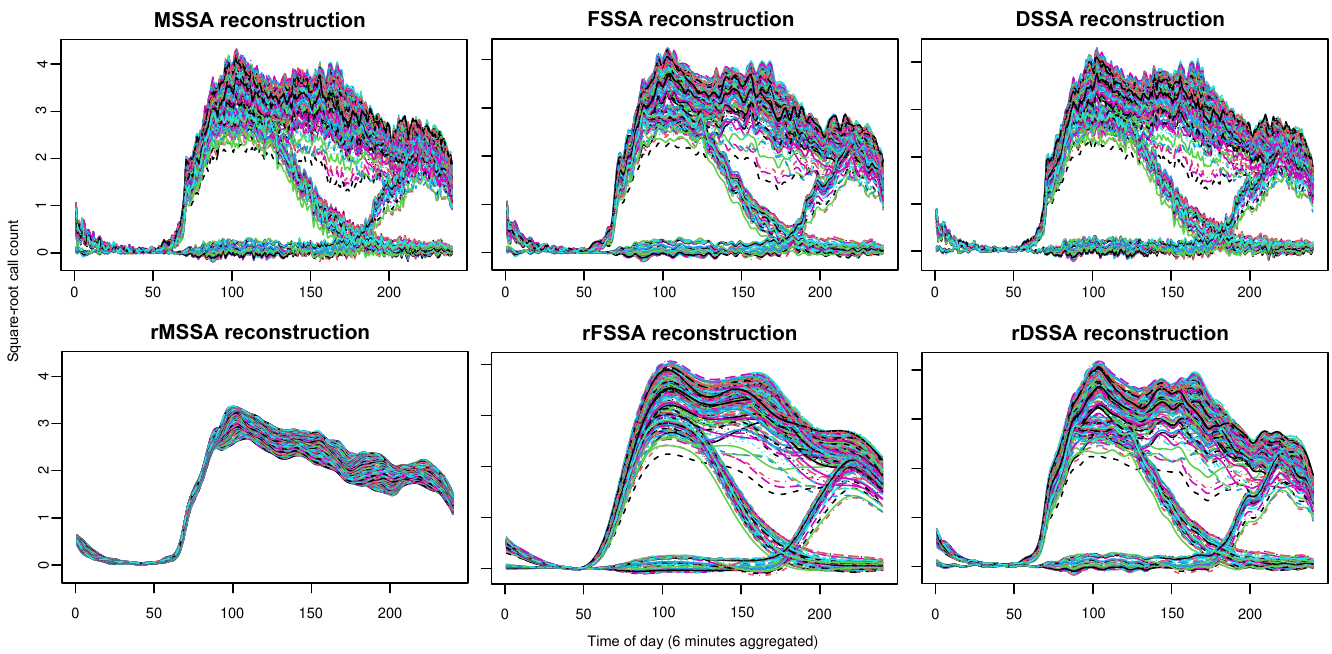}
    \caption{Reconstructed Callcenter curves.}
    \label{fig:cc-recon}
\end{subfigure}
\caption{Observed and reconstructed Callcenter data. Panel~(a) shows the observed daily call-volume curves. Panel~(b) shows the reconstructed curves obtained from MSSA, $\mathcal{F}$SSA, $\mathcal{D}$SSA, and their regularized counterparts.}
\label{fig0}
\end{figure}

The dataset consists of call-volume records collected from a bank call center in Israel during 1999. Each 24-hour period is divided into 240 six-minute intervals, and the number of calls in interval $i$ on day $j$ is denoted by $y_j(s_i)$, where $j=1,\ldots,365$ and $i=1,\ldots,240$. Let $\pmb{Y}\in\mathbb{R}^{n\times N}$ denote the resulting Callcenter data matrix, with $n=240$ intervals per day and $N=365$ daily curves. Figure~\ref{fig:cc-observed} displays the observed call-volume curves.

\subsubsection{Application of rMSSA, r$\mathcal{F}$SSA, and r$\mathcal{D}$SSA to Callcenter Data}
We apply MSSA, $\mathcal{F}$SSA, and $\mathcal{D}$SSA, along with their regularized counterparts rMSSA, r$\mathcal{F}$SSA, and r$\mathcal{D}$SSA, to the Callcenter data described in Section~\ref{CCdata}. For MSSA and rMSSA, the data matrix $\pmb{Y}$ is analyzed directly as a multivariate time series. For $\mathcal{D}$SSA and r$\mathcal{D}$SSA, the SVD and regularized SVD of $\pmb{Y}$ are used to construct empirical and smooth empirical basis elements, respectively. For $\mathcal{F}$SSA and r$\mathcal{F}$SSA, the discretized daily curves are represented using 100 B-spline basis functions. For r$\mathcal{F}$SSA, the regularization parameter was selected by minimizing GCV over the candidate grid $\{0.05,0.10,\cdots,1.00\},$ yielding $\alpha=0.25$. This selection was based on the observed Callcenter data, in contrast to the oracle-type selection used for r$\mathcal{F}$SSA in the simulation study.
 For each method, informative components are selected using the leading singular values and the corresponding $\pmb{w}$-correlation structure, following the standard SSA grouping strategy. The selected components are then used to reconstruct the Callcenter data, as shown in Figure~\ref{fig:cc-recon}.

The reconstructions obtained from MSSA, $\mathcal{F}$SSA, and $\mathcal{D}$SSA are shown in the first row of Figure~\ref{fig:cc-recon}. All three methods capture the dominant daily call-volume structure, but the resulting reconstructions retain some local variability that may reflect noise rather than systematic temporal patterns. The regularized reconstructions, shown in the second row of Figure~\ref{fig:cc-recon}, produce smoother estimates. In particular, r$\mathcal{F}$SSA and r$\mathcal{D}$SSA preserve the main structure of the daily curves while reducing high-frequency fluctuations. The rMSSA reconstruction also improves smoothness, but it appears to remove some informative local features along with the noise.

Overall, the Callcenter analysis demonstrates the value of incorporating regularization into $\mathcal{H}$SSA-based reconstruction. While MSSA, $\mathcal{F}$SSA, and $\mathcal{D}$SSA capture the main features of the daily call-volume curves, their reconstructions may retain local fluctuations that are less representative of the underlying signal. The regularized methods, particularly r$\mathcal{F}$SSA and r$\mathcal{D}$SSA, provide smoother reconstructions while preserving the dominant temporal structure. These results suggest that regularization can improve the interpretability of $\mathcal{H}$SSA reconstructions by reducing sensitivity to noisy short-scale variation.

\subsubsection{Callcenter Data Prediction}
\begin{figure}[!t]
\centering
 \includegraphics[width=\textwidth]{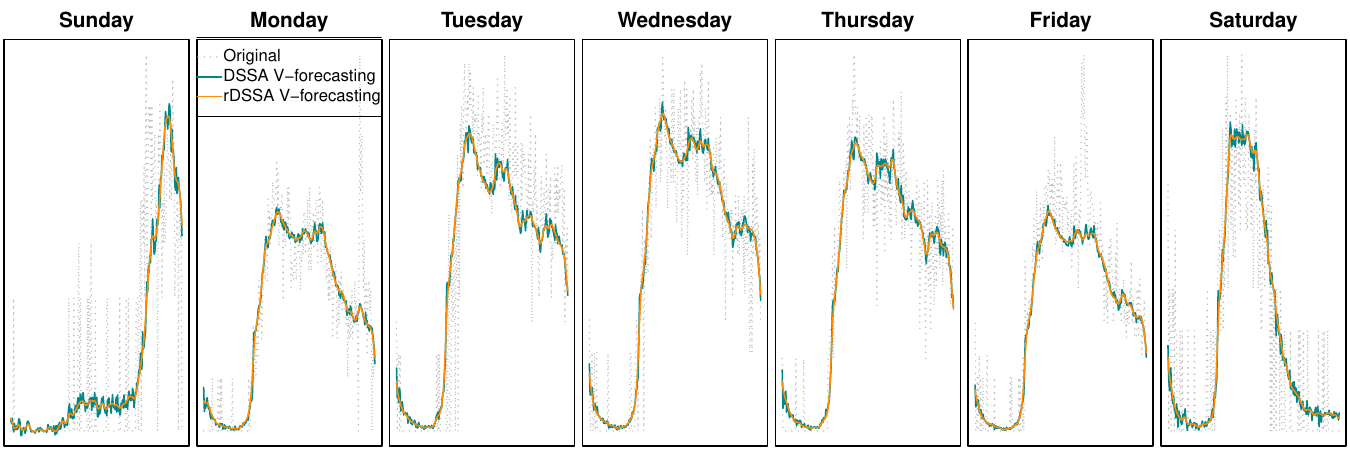}
 \caption{Prediction of the last seven days of the 1999 Callcenter data using vector forecasting with $\mathcal{D}$SSA and r$\mathcal{D}$SSA, compared with the observed curves.}
\label{fig:predCC}
\end{figure}

We use the first 358 days of the year to train the $\mathcal{D}$SSA and r$\mathcal{D}$SSA models and forecast the final seven days of the Callcenter data. Both recurrent and vector forecasting are applied, although Figure~\ref{fig:predCC} displays only the vector forecasts because the recurrent forecasts exhibit similar behavior. The results show that both models recover the main daily call-volume pattern. The $\mathcal{D}$SSA forecast is more responsive to local fluctuations, but this sensitivity may also introduce short-scale variation that is less representative of the underlying signal. In contrast, r$\mathcal{D}$SSA produces smoother forecasts while preserving the dominant daily structure, suggesting a more stable balance between fidelity to the observed curves and noise reduction.

Table~\ref{CCpredRMSE} reports the prediction RMSE for recurrent and vector forecasting over the final seven days of the Callcenter data. The three approaches produce very similar RMSE values for both forecasting methods. The non-regularized $\mathcal{D}$SSA model attains the smallest RMSE, but the differences relative to r$\mathcal{D}$SSA and r$\rightarrow\mathcal{D}$SSA are negligible. This indicates that regularization produces smoother forecasts without substantially reducing predictive accuracy. The results also show that vector forecasting is slightly more accurate than recurrent forecasting across all three models, although the improvement is small.

Overall, the Callcenter forecasting results show that recurrent and vector forecasting provide comparable predictive accuracy across the three $\mathcal{D}$SSA-based models. Although the non-regularized $\mathcal{D}$SSA model yields the smallest RMSE, the differences are minimal, indicating that regularization does not meaningfully reduce forecasting accuracy. Given the smoother forecasts obtained from r$\mathcal{D}$SSA and r$\rightarrow\mathcal{D}$SSA, regularization remains advantageous for producing interpretable forecasts of $\mathcal{H}$TS data.

\begin{table}[!h]
\centering
\begin{tabular}{lccc}
  \hline
Method & $\mathcal{D}$SSA & r$\mathcal{D}$SSA & r$\rightarrow \mathcal{D}$SSA \\ 
  \hline
Recurrent Forecasting & 0.34700 & 0.34872 & 0.34821  \\ 
Vector Forecasting & 0.34541 & 0.34714 & 0.34663 \\ 
   \hline
\end{tabular} 
\caption{Prediction RMSE for recurrent and vector forecasting of the final seven days of the 1999 Callcenter data using $\mathcal{D}$SSA, r$\mathcal{D}$SSA, and the sequentially regularized approach.}
\label{CCpredRMSE}
\end{table}

\section{Discussion}

This paper develops Hilbertian singular spectrum analysis, denoted by $\mathcal{H}$SSA, as a general framework for analyzing time series whose observations lie in a Hilbert space. By formulating SSA through trajectory operators in product Hilbert spaces, the proposed framework provides a unified perspective for scalar, multivariate, functional, and image-valued time series. In particular, classical SSA, MSSA, and $\mathcal{F}$SSA can be viewed as compatible representations within the broader $\mathcal{H}$SSA formulation. This perspective clarifies the common operator structure underlying these methods and provides a coherent foundation for reconstruction and forecasting of $\mathcal{H}$TS data.

The distinction between the unifying framework and the data-adaptive methodology is important. The theoretical foundation of $\mathcal{H}$SSA builds on the operator-based construction of $\mathcal{F}$SSA, with classical SSA, vertically stacked MSSA, and $\mathcal{F}$SSA recovered by taking $\mathbb{H}=\mathbb{R}$, $\mathbb{H}=\mathbb{R}^{p}$, and $\mathbb{H}=L^{2}(\tau)$, respectively.

A central contribution of this work is the development of data-adaptive SSA, $\mathcal{D}$SSA, which constructs a reduced empirical representation to improve computational scalability for high-dimensional $\mathcal{H}$TS. The execution times reported in Table~\ref{execT} illustrate the computational advantages of this representation relative to the fixed-basis $\mathcal{F}$SSA implementation considered in our study. These findings concern the representations and implementations evaluated, rather than an inherent computational limitation of every $\mathcal{F}$SSA implementation. We also introduced regularized versions of the proposed methods through rSVD and r$\mathcal{H}$SVD formulations. These regularized approaches directly incorporate smoothness into the decomposition and provide a principled mechanism for reducing short-scale noise in the extracted components. The resulting r$\mathcal{H}$SSA and r$\mathcal{D}$SSA methods improve the smoothness of the reconstructed signals and can enhance stability while retaining competitive predictive performance within the SSA family.

The simulation studies and empirical Callcenter analysis demonstrate the practical value of the proposed framework. In reconstruction, regularization improves smoothness, stability, and interpretability, and often reduces RMSE in noisy or periodic settings. The results also show that $\mathcal{D}$SSA and r$\mathcal{D}$SSA provide a favorable balance between accuracy and computational efficiency, making them especially useful for large-scale or finely discretized $\mathcal{H}$TS data. In forecasting, recurrent and vector forecasting based on $\mathcal{D}$SSA and r$\mathcal{D}$SSA produce comparable predictive accuracy, with vector forecasting showing advantages in settings involving trend components. In the Callcenter application, regularization yields smoother and more stable forecasts without substantially compromising prediction accuracy.

Developing reliable smoothing-parameter selection procedures for dependent observations remains an important direction for future research. Standard GCV can be unreliable when error correlation is ignored and may select insufficient smoothing \citep{Wang1998smoothing}. This issue deserves particular attention in SSA, where overlapping lagged vectors introduce dependence among trajectory columns. Future work will investigate correlation-adjusted GCV and validation procedures that preserve temporal ordering, including blocked and rolling-origin approaches, and assess their effectiveness for reconstruction and forecasting.

The forecasting comparisons in this study are restricted to the SSA-family methods considered here. Accordingly, our findings on relative forecasting performance apply within this family. Although previous work has compared $\mathcal{F}$SSA with non-SSA forecasting methods \citep{trinka2023}, extending such comparisons to the approaches studied here remains a direction for future work.

Overall, this work establishes $\mathcal{H}$SSA as a unifying framework for Hilbert-space-valued time series. The proposed data-adaptive and regularized formulations broaden the applicability of SSA-based methods and provide practical tools for reconstruction and forecasting in complex data settings. Further research may investigate theoretical properties of the regularized estimators, prediction intervals for r$\mathcal{H}$SSA forecasting, and extensions that accommodate nonlinear temporal dependence or hybrid machine learning representations.

\bibliographystyle{sn-vancouver-ay}
\bibliography{references}

\end{document}